\documentclass[11pt,a4paper]{article}

\usepackage[utf8]{inputenc}
\usepackage[T1]{fontenc}
\usepackage{lmodern}
\usepackage[margin=2.4cm]{geometry}
\usepackage{amsmath,amssymb}
\usepackage{graphicx}
\usepackage{booktabs}
\usepackage{multirow}
\usepackage{threeparttable}
\usepackage{array}
\usepackage[font=small,labelfont=bf]{caption}
\usepackage{authblk}
\usepackage{microtype}
\usepackage{xcolor}
\usepackage[numbers,sort&compress]{natbib}
\usepackage[colorlinks=true,linkcolor=blue!60!black,citecolor=blue!60!black,urlcolor=blue!60!black]{hyperref}

\graphicspath{{figures/}}

\newcommand{\PhiS}{\Phi_S}
\newcommand{\Vfit}{V_\mathrm{fit}}
\newcommand{\Vexact}{V_\mathrm{exact}}
\newcommand{\Ffinal}{F_\mathrm{final}}
\newcommand{\Fmean}{F_\mathrm{mean}}
\newcommand{\us}{\textmu s}
\newcommand{\dev}[1]{\texttt{#1}}

\title{Radical-pair spin dynamics as an exactly verifiable\\hardware benchmark for open-system quantum simulation}

\author{Chi-Sheng Chen}
\affil{Brain Research Center, National Tsing Hua University, Hsinchu, Taiwan}
\date{28 December 2026}

\begin{document}
\maketitle

\begin{abstract}
Benchmarks for open-system quantum simulation need a reference that is exact and a score that asks whether a
physical prediction came out right. The radical pair of spin chemistry provides both. Two electron spins coupled
to spin-1/2 nuclei and recombining through Haberkorn's non-Hermitian generator fit on four qubits; the singlet
yield $\PhiS(\theta)$ against field angle solves a linear-algebra problem exactly and is mirror-symmetric. We
score a device by the anisotropy visibility $\Vfit$ of $\PhiS(\theta)$ and by the sign of its angular shape, and
implement the recombination in three ways: unitary circuits with a classical decay kernel, a quantum-jump
unravelling, and a post-selected non-Hermitian route. All three converge to the exact solution, the first within
16 Trotter steps (about 200 two-qubit gates) in a scaled regime far from biological conditions. Under simulated
gate noise $\Vfit$ keeps about 80\,\% of its value where the fidelity of the deepest circuits has halved. On IBM
Heron processors the first route passed on \dev{ibm\_kingston} (shape correlation 0.98; $\Vfit = 0.063 \pm 0.003$,
64\,\% of the 0.098 that the same circuits give without noise; the exact value is 0.067) and on
\dev{ibm\_marrakesh} (0.97). It failed on \dev{ibm\_fez} with an inverted curve, traced to a faulty hub qubit that
neither the calibration data nor the yield level flagged; a rerun without that qubit passed. The post-selected
route first failed on \dev{ibm\_kingston}, also inverted; same-day controls show that idle time alone inverts the
curve, and with dynamical decoupling and half the checks it passes ($\Vfit = 0.073 \pm 0.013$ against 0.094
without noise, correlation 0.69). Simulated circuits also converge at 8 and 12 qubits, where the exact reference
takes 0.14\,s and 87\,s per angle; memory limits our dense solver to about 16 qubits.
\end{abstract}

\section{Introduction}

Hardware benchmarks for quantum computers have largely been built around fidelity: randomised benchmarking
reports gate fidelities \cite{Magesan2011}, quantum volume and mirror circuits report the heavy-output or
return probability of random circuits \cite{Cross2019,Proctor2022}, and application benchmarks compare an
observable with a classical reference \cite{Lubinski2023,Tomesh2022}. Machine-learning applications offer no
exact reference: hybrid quantum--classical models for image and text generation, for example, are scored with
statistical quality metrics against classical baselines \cite{ChenHou2025,ChenKuo2025text}, so a poor score does
not tell a device error from a limitation of the model. For closed-system simulation exact
references are available up to the limits of state-vector or tensor-network methods. For open-system
simulation, which is where many of the proposed near-term applications in chemistry and biology live
\cite{Cao2019,Marais2018}, the situation is worse on both counts: the reference dynamics are generated by a
non-unitary map that must itself be approximated on the device
\cite{Sweke2015,Hu2020,Schlimgen2021}, and most benchmarks do not ask whether the physics the map encodes was
reproduced, only how far the output state drifted.

\begin{figure}[tbp]
\centering
\includegraphics[width=\textwidth]{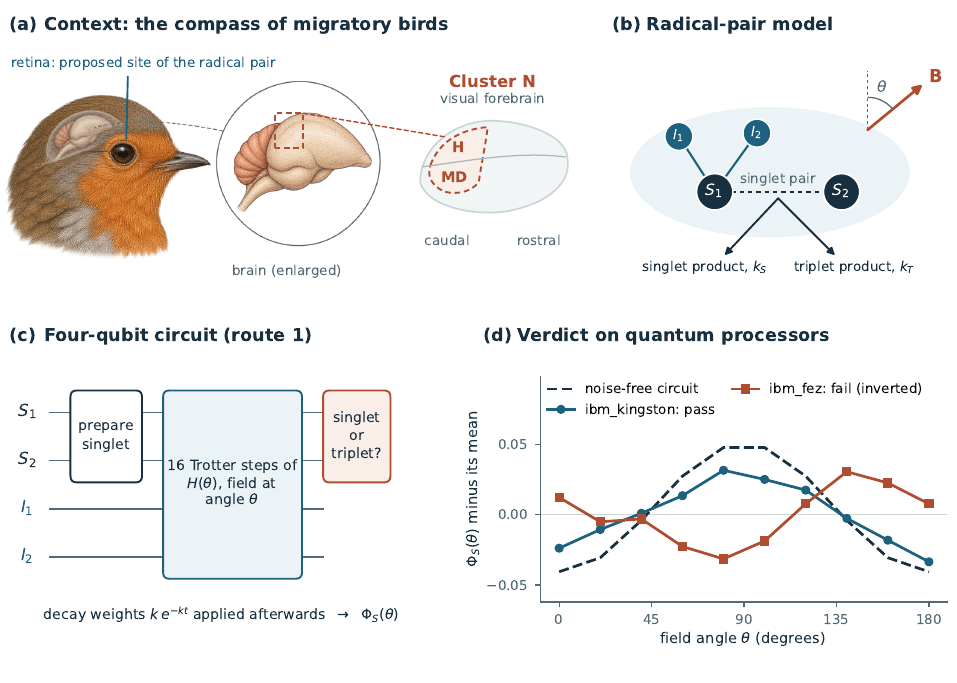}
\caption{Overview. (a) Context only; nothing in this panel is simulated here. The radical pair of the proposed
avian compass is thought to form in the retina \cite{Ritz2000,Xu2021}. Cluster N, a region of the visual forebrain
in the posterior hyperpallium (H) and the dorsal mesopallium (MD), is active in night vision \cite{Mouritsen2005},
and European robins with lesions there no longer orient by the magnetic compass \cite{Zapka2009}. Schematic; the
dashed outlines are approximate. (b) The benchmark model: two electron spins, two nuclear spins coupled to S$_1$, and
spin-selective recombination in a field at angle $\theta$. (c) Route 1 on four qubits. (d) Two hardware runs of
this circuit with the mean over angles subtracted: \dev{ibm\_kingston} reproduces the shape of the noise-free
reference (correlation $+0.98$), \dev{ibm\_fez} returns it inverted ($-0.67$); Sec.~\ref{sec:hardware}.}
\label{fig:overview}
\end{figure}

The radical-pair mechanism of spin chemistry \cite{Steiner1989,Hore2016} is an unusually clean open quantum
system. Two electron spins are born in a singlet state, precess under Zeeman and hyperfine interactions, and
recombine through spin-selective channels described by Haberkorn's non-Hermitian generator
\cite{Haberkorn1976,Fay2018}. The experimentally accessible quantity, the singlet recombination yield $\PhiS$,
depends on the angle $\theta$ between the external field and the hyperfine principal axis, and this anisotropy
is the basis of the proposed magnetic compass of migratory birds \cite{Schulten1978,Ritz2000}
(Fig.~\ref{fig:overview}). For a minimal
model the yield is not an approximation: it is the exact solution of a Sylvester equation in a
$2^n$-dimensional Hilbert space, and for $n \le 12$ it is computed in seconds to minutes. The angular
dependence is in addition protected by an exact mirror symmetry, $\PhiS(\theta) = \PhiS(\pi - \theta)$, that
follows from the form of the Hamiltonian alone. 

Radical pairs have been simulated on quantum computers before. Rost et al.\ \cite{Rost2020} used the inherent
decoherence of an IBM processor to model thermal relaxation in spin-chemistry systems, and Tolunay et al.\
\cite{Tolunay2023} simulated quantum beats of two radical pairs on \dev{ibm\_lagos} and compared the singlet
probability with experiment. Zhang et al.\ \cite{Zhang2023} and Oh et al.\ \cite{Oh2024} applied non-unitary
algorithms to the avian-compass model on a circuit simulator. Closest to our route 1, Alvarez et al.\
\cite{Alvarez2024} Trotterised the coherent dynamics, applied the recombination as a classical exponential decay,
found about 15 Trotter steps sufficient, and studied the angle-dependent singlet yield under a device noise model;
the unitary-circuit-plus-kernel construction is therefore not new here. Biswas and Talaganis \cite{Biswas2025} ran
four-qubit electron--nucleus circuits at different field strengths on \dev{ibm\_brisbane}. What we add is a
benchmark: an exact reference for the angle-resolved recombination yield, a formal score with a pass/fail verdict
that includes the sign of the anisotropy, two further routes that realise the recombination on the device, and
repeated hardware runs with controls that explain the failures. To be explicit about what this paper is: it is a benchmark for quantum
processors, and the radical pair is the source of the model, not the object of study. The biological question,
whether cryptochrome in the avian retina functions as a radical-pair compass
\cite{Ritz2000,Hore2016,Xu2021}, is not addressed, and Sec.~\ref{sec:discussion} quantifies how far the
benchmark regime is from that of the protein \cite{Benjamin2025}.

We propose this system as a hardware benchmark and report its first implementation. Our contributions are:
(i) an exact, triply cross-checked reference solver with closed-form limits (Sec.~\ref{sec:model});
(ii) a benchmark score, the fit-based anisotropy visibility, together with a verdict that requires the angular
dependence to have the right sign, a criterion we show is not optional (Sec.~\ref{sec:score});
(iii) three circuit-level implementations of the non-Hermitian recombination and their convergence and
resource properties (Sec.~\ref{sec:circuits});
(iv) a characterisation of how the score responds to gate noise relative to state fidelity, including the
rejection of our own initial hypothesis that it would be the more fragile quantity (Sec.~\ref{sec:noise});
(v) a mitigation study on device noise models (Sec.~\ref{sec:mitigation});
(vi) runs on three IBM Heron processors in which the benchmark separated devices that reproduced the angular shape
from one that produced an inverted anisotropy because of a faulty qubit that its calibration data did not show,
confirmed by a rerun without that qubit, and in which the non-unitary route failed on idle-time error,
diagnosed by same-day controls and recovered with dynamical decoupling (Sec.~\ref{sec:hardware}); and
(vii) a scaling study to 12 qubits (Sec.~\ref{sec:scaling}). Sec.~\ref{sec:repro} describes the code and the
stored records behind the numbers.

\section{Model and exact reference}
\label{sec:model}

\subsection{Hamiltonian and recombination}

We consider two electron spins $\mathbf{S}_1, \mathbf{S}_2$ and $m$ spin-1/2 nuclei $\mathbf{I}_i$ coupled to
$\mathbf{S}_1$,
\begin{equation}
H = \omega\,\hat{n}(\theta)\cdot(\mathbf{S}_1+\mathbf{S}_2)
  + \sum_i \mathbf{S}_1\cdot\mathsf{A}_i\cdot\mathbf{I}_i
  + J\,\mathbf{S}_1\cdot\mathbf{S}_2
  + D\,(3S_{1z}S_{2z} - \mathbf{S}_1\cdot\mathbf{S}_2),
\label{eq:H}
\end{equation}
with $\omega = \gamma_e B$, the field direction $\hat n(\theta) = (\sin\theta, 0, \cos\theta)$ in the principal
frame of the hyperfine tensors $\mathsf{A}_i = \mathrm{diag}(A_{ix}, A_{iy}, A_{iz})$, and exchange and dipolar
couplings $J, D$ (both zero in the benchmark model). The tensor form is essential: an isotropic hyperfine
coupling has no preferred axis and gives a $\theta$-independent yield (we verify this explicitly).
Recombination follows Haberkorn's master equation \cite{Haberkorn1976}
\begin{equation}
\dot\rho = -i[H,\rho] - \{K,\rho\},\qquad K = \tfrac{k_S}{2}P_S + \tfrac{k_T}{2}P_T,
\label{eq:haberkorn}
\end{equation}
with singlet and triplet projectors $P_S, P_T$ and rate constants $k_S, k_T$. The pair is born in the singlet
state with unpolarised nuclei, $\rho_0 = P_S/2^m$, and the singlet yield is
$\PhiS = k_S\int_0^\infty \mathrm{Tr}[P_S\rho(t)]\,dt$.

\subsection{Exact solution}

Because the Haberkorn generator contains no jump term,
$\rho(t) = e^{-iH_\mathrm{eff}t}\rho_0 e^{+iH_\mathrm{eff}^\dagger t}$ with $H_\mathrm{eff} = H - iK$, and the
time integral $X = \int_0^\infty\rho\,dt$ satisfies the Sylvester equation
\begin{equation}
(iH + K)X + X(iH + K)^\dagger = \rho_0,\qquad \PhiS = k_S\,\mathrm{Tr}[P_S X].
\label{eq:sylvester}
\end{equation}
We solve it in three independent ways: as a sparse linear system in Liouville space ($4^n$ dimensions, used
up to $n = 5$), by a Schur decomposition and triangular Sylvester solve in Hilbert space ($2^n$)
\cite{Bartels1972}, and by a single eigendecomposition of $H_\mathrm{eff}$ with the yield written as a quadratic
form over nuclear basis states (used at $n = 12$, where the triangular solve scales unfavourably). The three
agree to $10^{-10}$, and all agree to $10^{-15}$ with two closed forms we derive for $J = D = 0$: the $\Delta g$
mechanism without nuclei,
\begin{equation}
\PhiS = \frac{k_S\,[k_T(k_S+k_T)+\Delta^2]}{(k_S+k_T)(k_Sk_T+\Delta^2)},\qquad \Delta = \omega_1-\omega_2,
\end{equation}
and one isotropic nucleus at zero field with $k_S = k_T = k$,
$\PhiS = 5/8 + (3/8)\,k^2/(k^2+a^2)$. Yield conservation $\PhiS + \Phi_T = 1$ and the mirror symmetry below
hold to $10^{-16}$. An independent QuTiP \cite{QuTiP2013} time integration of the same superoperator reproduces
$\PhiS$ to $10^{-10}$.

\subsection{Mirror symmetry}
\label{sec:mirror}

A rotation by $\pi$ about the $x$ axis of every spin maps $S_y \to -S_y$, $S_z \to -S_z$ and leaves the
diagonal hyperfine, exchange and dipolar terms invariant, while sending $\hat n(\theta)\cdot\mathbf{S}$ to
$\hat n(\pi-\theta)\cdot\mathbf{S}$. The singlet projector and the unpolarised initial state are invariant, so
\begin{equation}
\PhiS(\theta) = \PhiS(\pi - \theta)
\label{eq:mirror}
\end{equation}
exactly. The rotation also flips every nuclear basis state, so for a single nuclear configuration $c$ the relation
is $\Phi_c(\theta) = \Phi_{\bar c}(\pi-\theta)$ with $\bar c$ the complement of $c$; the curve of one
configuration need not be symmetric by itself. This symmetry is what makes the angular dependence a \emph{prediction}: a correct simulation must
reproduce not only the magnitude of the modulation but its sign and its symmetry about $90^\circ$, and we use
this in Secs.~\ref{sec:score} and \ref{sec:hardware}.

\subsection{Benchmark regime}
\label{sec:regime}

\begin{figure}[tbp]
\centering
\includegraphics[width=\textwidth]{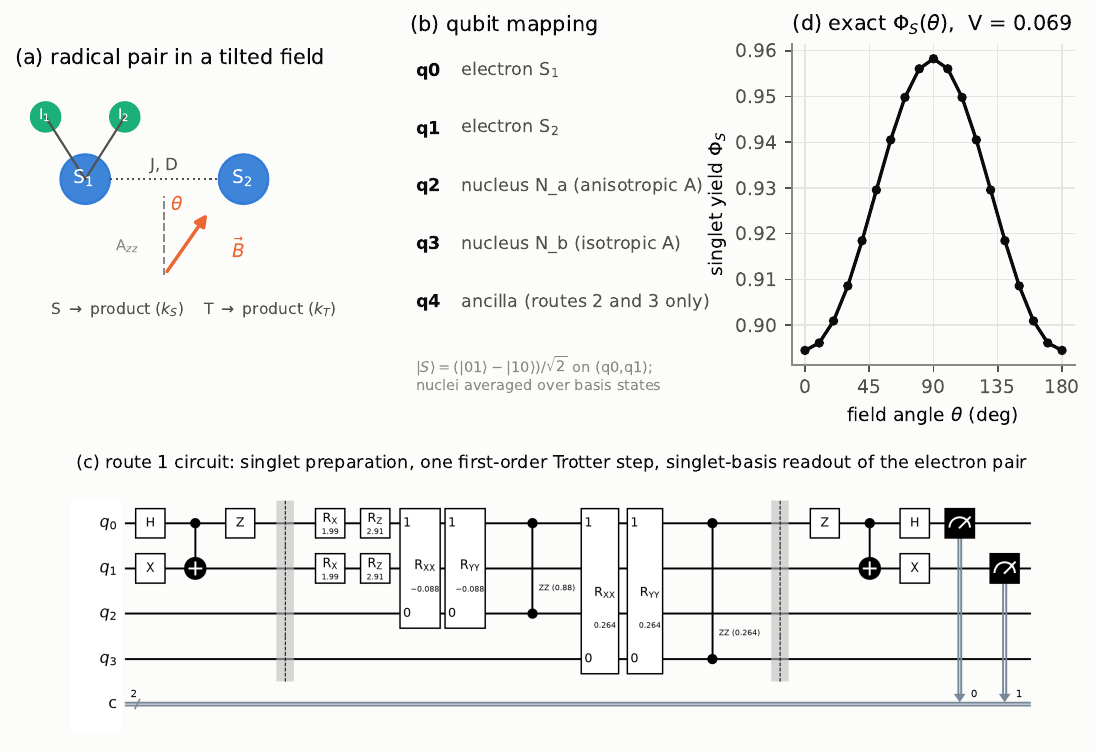}
\caption{(a) Two electron spins with anisotropic (I$_1$) and isotropic (I$_2$) hyperfine couplings in a field
at angle $\theta$ to the hyperfine axis; spin-selective recombination with rates $k_S, k_T$. (b) Qubit mapping.
(c) Route-1 circuit: singlet preparation, one first-order Trotter step and singlet-basis readout of the
electron pair. (d) Exact
$\PhiS(\theta)$ of the benchmark model, $V = 0.069$, mirror-symmetric about $90^\circ$.}
\label{fig:model}
\end{figure}

Units: couplings in mT converted to rad/\us{} with $\gamma_e$, rates in \us$^{-1}$. The benchmark model has two
nuclei on $\mathbf{S}_1$ with tensors $\mathsf{A}_a = \gamma_e(-0.1, -0.1, 1.0)$\,mT (anisotropic) and
$\mathsf{A}_b = \gamma_e(0.3, 0.3, 0.3)$\,mT (isotropic), $k_S = k_T$, and $J = D = 0$. The dimensionless
quantities that control feasibility are $x = A_{zz}/k$, the number of hyperfine oscillations per recombination
lifetime (over $2\pi$), and $y = \omega/A_{zz}$. A scan over $(x, y)$ (Appendix~\ref{app:regime}) shows that the
number of first-order Trotter steps needed for the yield to converge to within $5\times10^{-3}$ grows from 8 at
$x = 0.5$ to above 128 at $x = 9$, independently of the Trotter order, because the step must resolve the
singlet oscillation itself. We adopt $x = 1$, $y = 2$ ($k_S = k_T = 176$\,\us$^{-1}$, $B = 2$\,mT), which gives
$\Vexact = 0.069$ and convergence at 16 steps. This is a scaled regime chosen for hardware feasibility;
cryptochrome conditions ($x \sim 10$--$100$, $B = 0.05$\,mT) would require an order of magnitude more depth
(Sec.~\ref{sec:discussion}). Figure~\ref{fig:model} summarises the model, the qubit mapping, one Trotter step
and the exact $\PhiS(\theta)$.

\section{Benchmark score}
\label{sec:score}

\subsection{Visibility and its estimator bias}

The natural score is the relative modulation depth $V = (\Phi_{\max} - \Phi_{\min})/\bar\Phi$ over the angular
sweep. As a range statistic it is biased upward by any zero-mean noise in the individual $\PhiS(\theta_i)$
estimates: adding Gaussian noise of standard deviation $\sigma$ to the exact 19-point curve raises the expected
$V$ by 0.015 at $\sigma = 0.004$ and by 0.034 at $\sigma = 0.008$, comparable to $\Vexact$ itself. At 1000
shots per circuit the noise floor of the range statistic (the $V$ one would measure with \emph{no} systematic
error) exceeds the Trotter-limited ideal value (0.110 vs 0.093 in the first regime we studied), so a noisy
device can appear to ``recover'' visibility through variance alone. We therefore use a fit-based definition:
$\PhiS(\theta)$ is fitted by least squares to $\{1, \cos 2\theta, \cos 4\theta\}$, the harmonics permitted by
the mirror symmetry and the $\theta\to\theta+\pi$ periodicity, and $\Vfit$ is the range of the fitted curve
over its mean. Its noise bias is 30 times smaller ($<10^{-3}$ at $\sigma = 0.008$). We report both; $\Vfit$ is
the formal score.

\subsection{Verdict}
\label{sec:verdict}

A device passes when (i) $\Vfit$ of its raw yield curve exceeds three times its shot-noise standard error and
(ii) the raw curve's angular dependence correlates positively (Pearson $r > 0.5$) with the reference computed
without noise for the same circuits, that is, with the same number of Trotter steps and the same time grid. We
call this the Trotter-limited reference. It differs from the exact curve when the time grid is coarse, as on
hardware (Sec.~\ref{sec:protocol}), so $\Vfit$ of a run is to be compared with the reference and not only with
$\Vexact$. Criterion (ii) is not a tuning knob: by Sec.~\ref{sec:mirror} the sign and symmetry of the modulation
are exact predictions. Uniform depolarisation only scales the contrast, and in every replay of our circuits on a
device noise model the sign survived (Sec.~\ref{sec:hardware}), so an inverted curve points to an error that these
models do not contain. It is a wrong answer however large $\Vfit$ is. We added (ii) after the first \dev{ibm\_fez} run (Sec.~\ref{sec:hardware}) exposed
that $\Vfit$ alone would have scored an inverted curve as a $14\sigma$ detection; the criterion is applied
identically to every run.

\subsection{What the mirror symmetry can and cannot detect}
\label{sec:symnoise}

The mirror symmetry gives a second diagnostic, and it is important to see what it does not cover. Let $U_x$ be the
$\pi$ rotation about $x$ of every spin. Conjugation by $U_x$ maps $H(\theta)$ to $H(\pi-\theta)$ and leaves $P_S$,
$K$ and $\rho_0$ invariant (Sec.~\ref{sec:mirror}), and it maps the Trotter circuit for $\theta$ gate by gate onto
the circuit for $\pi-\theta$. A noise channel $\mathcal{E}$ that is covariant under $U_x$,
$\mathcal{E}(U_x\rho U_x^\dagger) = U_x\mathcal{E}(\rho)U_x^\dagger$, therefore leaves
$\PhiS(\theta) = \PhiS(\pi-\theta)$ exact however strong it is. Since $U_x$ maps $X \to X$, $Y \to -Y$, $Z \to -Z$,
every Pauli channel is covariant, and so are depolarising noise, dephasing and Pauli-twirled gate errors. A coherent
rotation about $y$ or $z$ is not covariant, and neither is amplitude damping toward $|0\rangle$, since $U_x$
exchanges $|0\rangle$ and $|1\rangle$.

A coherent rotation about $x$ is covariant, and it can still invert the curve: an extra $X$ rotation of 0.3\,rad
per Trotter step on $\mathbf{S}_1$ gives a perfectly symmetric yield curve whose correlation with the reference is
$-0.92$ (Appendix~\ref{app:symnoise}). This is the type of error the diagnosis of \dev{ibm\_fez} finds
(Sec.~\ref{sec:diagnosis}). Symmetry about $90^\circ$ is thus neither sufficient for a correct curve nor, because
relaxation always breaks it a little, a fair requirement on a device. The verdict therefore uses the sign of the
shape correlation and reports the asymmetry separately. Appendix~\ref{app:symnoise} gives the argument, the
numerical check and the measured asymmetry of every hardware run.

\section{Circuit implementation}
\label{sec:circuits}

\subsection{Encoding and Trotterisation}

Qubits 0 and 1 carry the electron spins, qubits 2 to $m+1$ the nuclei, followed by ancillas where a route
needs them. The singlet is prepared by X, H, CNOT, Z on the electron pair and read out by the inverse sequence,
so that the computational outcome 00 is the singlet. The unpolarised nuclear state is realised by averaging over
the $2^m$ nuclear basis states (4 circuits per angle for $m = 2$). The Hamiltonian is written once as a list of
2-local Pauli terms (Zeeman: $\tfrac{\omega}{2}(n_x X + n_z Z)$ per electron; hyperfine:
$\tfrac{A_k}{4}\sigma_k\sigma_k$ per nucleus and axis; exchange and dipolar: $XX$, $YY$, $ZZ$ on the electron
pair) that both the exact solver and the circuit consume, and exponentiated term by term with $R_X$, $R_Z$,
$R_{XX}$, $R_{YY}$, $R_{ZZ}$ gates \cite{Lloyd1996,Suzuki1976}. The first-order step has 10 rotations (6
two-qubit) for $m = 2$ and $J = D = 0$; a second-order Strang step is implemented but brings no reduction in depth here, because
the step size is set by the singlet oscillation rather than by the splitting error
(Fig.~\ref{fig:convergence}b). A numpy state-vector engine applies exactly the same rotation sequence and the
same decay operator to a batch of nuclear basis states and is verified against the Qiskit \cite{Qiskit2024}
circuits to $10^{-12}$; it provides infinite-shot evaluations of every circuit family and is what the
convergence gate uses.

\subsection{Three recombination routes}

\paragraph{Route 1 (unitary circuits, classical kernel).}
For $k_S = k_T = k$ the Haberkorn decay is the scalar $e^{-kt}$, so $\PhiS = k\int e^{-kt}p_S(t)\,dt$ with
$p_S$ the singlet probability of the unitary dynamics. Circuits at a grid of times $t_j$ measure $p_S(t_j)$;
the integral is evaluated with weights that integrate the exponential kernel analytically against a
piecewise-linear $p_S$. This detail matters: the trapezoid rule needed at least 48 grid intervals regardless of
the physics, whereas with the exact kernel 8 intervals bring $\Vfit$ within the $5\times10^{-3}$ gate in the benchmark
regime (0.072 against 0.067) and 16 within $10^{-3}$. Four intervals are not enough for that: they give 0.098. The
hardware runs use four to save quota, and are compared with that value (Sec.~\ref{sec:protocol}). For $k_S \ne k_T$ the route is a model approximation; at $k_T = 3k_S$ its
bias in $V$ is 0.013 in the benchmark regime.

\paragraph{Route 2 (quantum jump).}
One Trotter step is followed by a recombination check: after the inverse singlet preparation, two ancillas
receive $R_Y$ rotations with $\sin^2(a/2) = 1 - e^{-k_{S,T}\,dt}$ controlled on the singlet and triplet
subspaces respectively, are measured and reset, and the preparation is undone. A 1 on either ancilla is a
recombination event through that channel and ends the trajectory classically; survivors at $T_{\max}$ are
assigned by a final singlet/triplet measurement. The no-jump branch implements exactly
$e^{-K\,dt} = e^{-k_S dt/2}P_S + e^{-k_T dt/2}P_T$. Checks are placed at step midpoints,
$U(dt/2)[\,\mathcal{C}\,U(dt)]^{N-1}\mathcal{C}\,U(dt/2)$, which turned a first-order estimator into one
accurate to $10^{-4}$ at 40 steps. One circuit per angle and nuclear configuration; $\PhiS$ is the fraction of
trajectories ending in the singlet channel. Exact for any $k_S, k_T$ (bias $8\times10^{-4}$ at $k_T = 3k_S$).

\paragraph{Route 3 (non-Hermitian, post-selected).}
The same midpoint schedule with a single ancilla implementing the no-jump operator; shots in which the ancilla
ever fired are discarded, and the kept fraction times the singlet probability of the kept shots estimates
$\mathrm{Tr}[P_S\tilde\rho(t_j)]$ of the un-normalised state, integrated with the same exponential-kernel
weights. Exact for any rates (bias $2\times10^{-3}$ at $k_T = 3k_S$). For $k_S = k_T$ the check is an
unconditional $R_Y$ and costs no two-qubit gates.

\subsection{Convergence and resources}

\begin{figure}[tbp]
\centering
\includegraphics[width=0.9\textwidth]{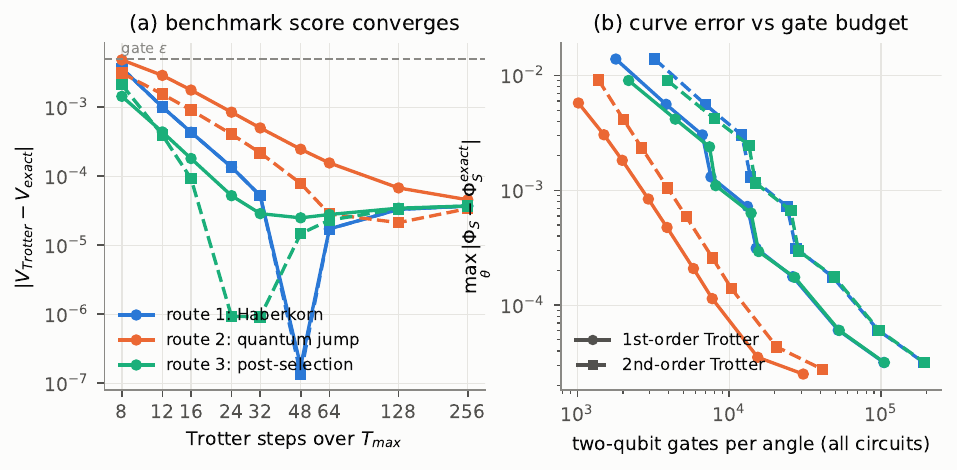}
\caption{Convergence of the three recombination routes: (a) $|V - \Vexact|$ versus Trotter steps (dashed:
gate $\varepsilon = 5\times10^{-3}$); (b) maximum curve error versus two-qubit gates per angle, first (solid)
and second (dashed) order.}
\label{fig:convergence}
\end{figure}

\begin{figure}[tbp]
\centering
\includegraphics[width=\textwidth]{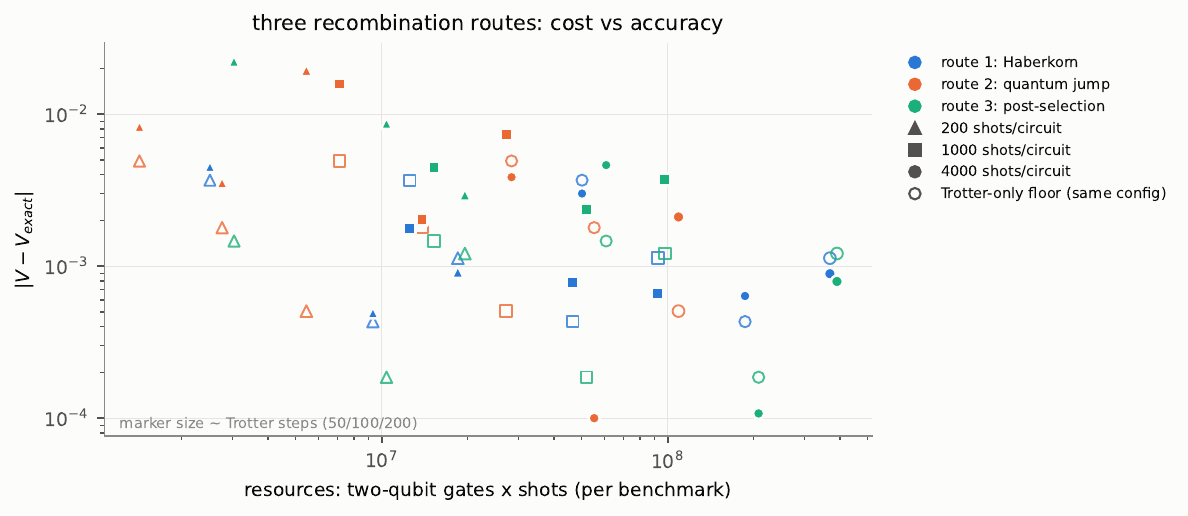}
\caption{Accuracy of $V$ versus total resources (two-qubit gates $\times$ shots) for the three routes at 8, 16
and 32 steps and 200--4000 shots per circuit; hollow markers: Trotter-only floor of each configuration.}
\label{fig:resources}
\end{figure}

Figure~\ref{fig:convergence} shows $|V - \Vexact|$ and the maximum curve error versus step count and versus
two-qubit gate count for the three routes. All pass the gate $|V - \Vexact| < 5\times10^{-3}$ at 8 steps in
the benchmark regime (errors $3.7\times10^{-3}$, $4.9\times10^{-3}$, $1.4\times10^{-3}$) and reach $10^{-4}$ by
24 steps. At 16 steps the deepest route-1 circuit transpiles to 194 CZ gates on a Heron processor; route 3
adds 16 mid-circuit measurements and resets (206 CZ); route 2's two-ancilla check gadget makes its single
circuit 3--4 times deeper (782--890 CZ). Figure~\ref{fig:resources} shows the cost--accuracy trade-off at
finite shots: route 2 needs the fewest shots per angle (one circuit) but the deepest circuit, route 1 the
shallowest circuits but a time grid; the Trotter-only floor of each configuration is shown as hollow markers.

\section{Noise sensitivity: visibility versus fidelity}
\label{sec:noise}

We injected depolarising or dephasing errors on every gate (two-qubit error $p$, one-qubit error $p/10$) into
the route-1 circuit set and simulated it exactly as density matrices, recording $\Vfit(p)$ and the mean state
fidelity of the circuit outputs against their ideal states, both averaged over the set ($\Fmean$) and
restricted to the deepest circuits ($\Ffinal$). Our initial hypothesis was that $V$ would decay faster than
fidelity. It does not, in either noise type or in either of the two regimes we tested: the initial log-slope
ratio $s_V/s_{\Ffinal}$ is 0.31 (depolarising) and 0.28 (dephasing), and $V$ halves at $p = 1.8\times10^{-3}$
where $\Ffinal$ has halved at $5.5\times10^{-4}$. The reason is simple: $V$ depends on a two-qubit observable's
angular contrast, whereas the state fidelity of a four-qubit output decays with every error channel. The data
support the complementary statement that is the one we make: at the noise level where $\Ffinal$ has halved,
$\Vfit$ retains 78\,\% (depolarising) and 81\,\% (dephasing) of its value. $V$ is thus a \emph{physically
meaningful target that a device with a collapsed state fidelity can still meet}, and its shot-noise detection
threshold, the noise level at which $\Vfit$ falls below three times its statistical error, is the quantity a
hardware run must beat (with 1000 shots per circuit it lies at $p \approx 10^{-2}$ for depolarising noise).
Table~\ref{tab:noise} lists the rejected hypothesis's numbers in full.

\begin{table}[tbp]
\centering
\caption{Noise sensitivity of the score and of state fidelity (route 1, benchmark regime). Slopes are initial
log-slopes $-\mathrm{d}\ln(\cdot)/\mathrm{d}p$; half-levels are the two-qubit error $p$ at which the quantity
has halved. The hypothesis ``$V$ decays faster than fidelity'' would require a slope ratio above 1.}
\label{tab:noise}
\begin{tabular}{llcccc}
\toprule
noise & quantity & $V$ & $\Vfit$ & $\Fmean$ & $\Ffinal$ \\
\midrule
\multirow{3}{*}{depolarising} & slope & 389 & 394 & 604 & 1238 \\
 & half-level $p$ & $1.90\times10^{-3}$ & $1.76\times10^{-3}$ & $1.41\times10^{-3}$ & $5.53\times10^{-4}$ \\
 & slope ratio to $\Ffinal$ & 0.31 & 0.32 & 0.49 & 1 \\
\midrule
\multirow{3}{*}{dephasing} & slope & 157 & 159 & 283 & 575 \\
 & half-level $p$ & $4.71\times10^{-3}$ & $4.41\times10^{-3}$ & $3.06\times10^{-3}$ & $1.25\times10^{-3}$ \\
 & slope ratio to $\Ffinal$ & 0.27 & 0.28 & 0.49 & 1 \\
\bottomrule
\end{tabular}
\end{table}

\section{Error mitigation on device noise models}
\label{sec:mitigation}

We ran the full angular sweep, all three routes and two mitigation methods on the noise models of two IBM
processors (\dev{ibm\_sherbrooke}, Eagle; \dev{ibm\_torino}, Heron) with 8000 shots per circuit. Zero-noise
extrapolation \cite{Temme2017,Li2017,Kim2023} folds the Trotter segments (scale factors 1, 3, 5; partial
folding of the first $m$ of $j$ steps gives fractional scale factors) and extrapolates $\PhiS(\theta)$ linearly
per angle. Probabilistic error cancellation \cite{Temme2017,vandenBerg2023} inverts a local two-qubit
depolarising channel whose strength is read from the backend's reported error of the pairs the circuit uses;
the inverse has quasi-probability norm $\gamma = (16 + 14p)/(16(1-p))$ per gate and sampling overhead
$\gamma^{2N}$. At benchmark depth $\gamma^N$ is 5--14 for route 1, 6--37 for route 3 and $10^3$--$10^4$ for
route 2, so PEC was run at 4 steps (same step size, truncated window) where $\gamma^N \approx 2$. Under the
fit-based score ZNE moved $V$ toward its Trotter-limited reference in 5 of 6 device--route cases and PEC in 5 of
6; two of the twelve improvements exceeded two standard errors (route 1: PEC on the Sherbrooke model,
$z = 2.7$; ZNE on the Torino model, $z = 2.0$), with the improvement growing as $\sqrt{\text{shots}}$. Route 2
cannot be helped by either method at this depth. These are the numbers of Table~\ref{tab:scores} (simulator
rows); we state them without a pass/fail gloss. The range-statistic version of the same table is
Table~\ref{tab:range} in Appendix~\ref{app:range}.

\begin{figure}[tbp]
\centering
\includegraphics[width=0.95\textwidth]{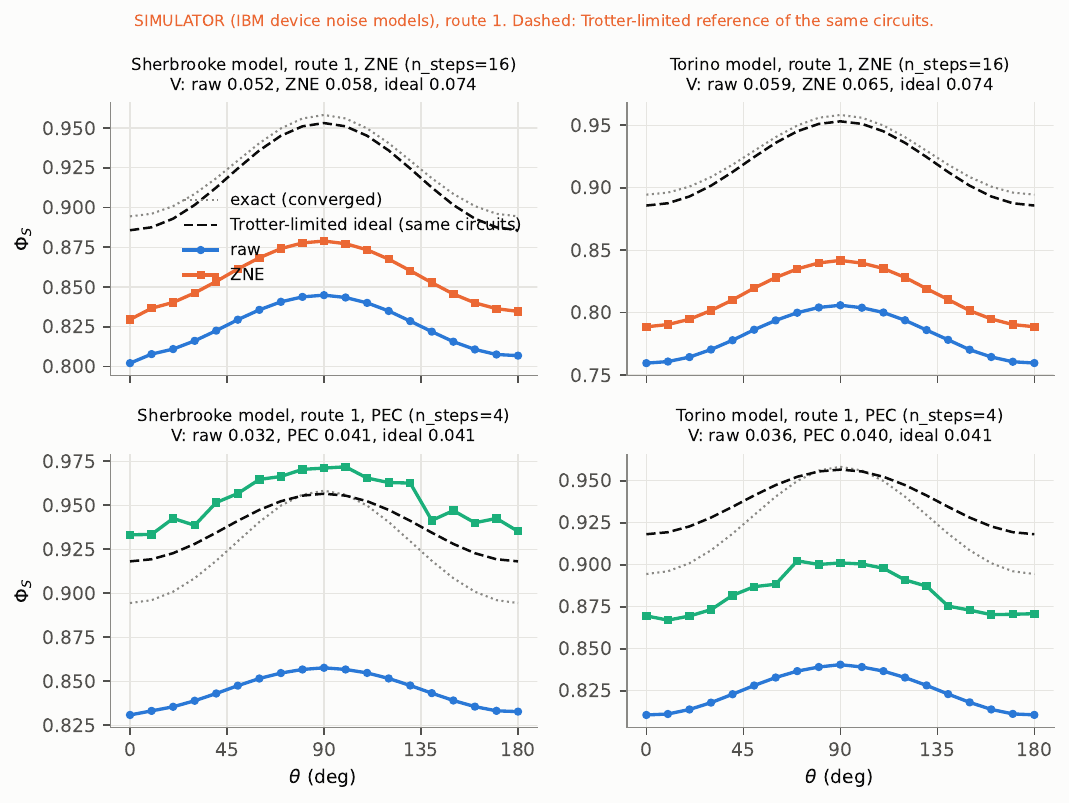}
\caption{Simulated route-1 yield curves $\PhiS(\theta)$ on the two device noise models: raw and ZNE at 16
steps (top), raw and PEC at 4 steps (bottom), with the exact and Trotter-limited reference curves. The
corresponding curves for routes 2 and 3 are in the repository (Sec.~\ref{sec:repro}).}
\label{fig:simcurves}
\end{figure}

\begin{table}[tbp]
\centering
\begin{threeparttable}
\caption{Benchmark scores. Simulator rows: fit-based visibility $\Vfit$ by device noise model, route and
mitigation (8000 shots per circuit); ``ideal'' is the Trotter-limited value of the same circuit configuration,
the reference any mitigation should reach. Hardware rows (16 steps, IBM Quantum; route 1 unless stated): raw yield level,
$\Vfit$ with its shot-noise standard deviation (bootstrap of the measured counts at every grid time, propagated through the decode; for route 3 this includes the post-selection loss), shape correlation with the Trotter-limited reference, and the
sign-aware verdict of Sec.~\ref{sec:verdict}. Rows affected by the $t=0$ layout artefact are kept and annotated,
not removed.}
\label{tab:scores}
\footnotesize
\setlength{\tabcolsep}{4pt}
\begin{tabular}{llcccccc}
\toprule
\multicolumn{8}{l}{\textit{Simulator (device noise models)}}\\
model & route & method & steps & $\Vfit$ raw & $\Vfit$ mitigated & $\Vfit$ ideal & $\Vexact$ \\
\midrule
Sherbrooke & 1 & ZNE & 16 & 0.0475 & 0.0524 & 0.0739 & 0.0691 \\
Sherbrooke & 1 & PEC & 4  & 0.0300 & 0.0382 & 0.0411 & 0.0691 \\
Sherbrooke & 2 & ZNE & 16 & 0.0128 & 0.0095 & 0.0712 & 0.0691 \\
Sherbrooke & 2 & PEC & 4  & 0.0101 & 0.0141 & 0.0421 & 0.0691 \\
Sherbrooke & 3 & ZNE & 16 & 0.0445 & 0.0464 & 0.0745 & 0.0691 \\
Sherbrooke & 3 & PEC & 4  & 0.0292 & 0.0285 & 0.0417 & 0.0691 \\
Torino & 1 & ZNE & 16 & 0.0593 & 0.0648 & 0.0739 & 0.0691 \\
Torino & 1 & PEC & 4  & 0.0361 & 0.0388 & 0.0411 & 0.0691 \\
Torino & 2 & ZNE & 16 & 0.0183 & 0.0205 & 0.0712 & 0.0691 \\
Torino & 2 & PEC & 4  & 0.0187 & 0.0843 & 0.0421 & 0.0691 \\
Torino & 3 & ZNE & 16 & 0.0556 & 0.0591 & 0.0745 & 0.0691 \\
Torino & 3 & PEC & 4  & 0.0348 & 0.0400 & 0.0417 & 0.0691 \\
\midrule
\multicolumn{8}{l}{\textit{Hardware (16 steps; route 1 unless stated)}}\\
backend & run & folds & level & $\Vfit$ raw $\pm$ sd & shape corr. & $\Vfit$ ZNE $\pm$ sd & verdict \\
\midrule
\dev{ibm\_fez} & minimal & 1, 3 & 0.740 & $0.051 \pm 0.004$ & $-0.67$ & $0.097 \pm 0.006$ & FAIL\tnote{a} \\
\dev{ibm\_kingston} & minimal & 1, 3 & 0.445 & $0.079 \pm 0.008$ & $+0.81$ & $0.061 \pm 0.013$ & PASS\tnote{b} \\
\dev{ibm\_kingston} & minimal\_raw & 1 & 0.846 & $0.063 \pm 0.003$ & $+0.98$ & --- & PASS\tnote{c} \\
\dev{ibm\_kingston} & zne\_partial & 1, 1.5, 2 & 0.447 & $0.114 \pm 0.008$ & $+0.95$ & $0.151 \pm 0.017$ & PASS\tnote{b} \\
\dev{ibm\_fez} & fez\_avoid23 & 1 & 0.770 & $0.032 \pm 0.004$ & $+0.89$ & --- & PASS\tnote{d} \\
\dev{ibm\_kingston} & route3\_raw & 1 & 0.747 & $0.082 \pm 0.014$ & $-0.48$ & --- & FAIL\tnote{e} \\
\dev{ibm\_kingston} & route1\_r3layout & 1 & 0.828 & $0.068 \pm 0.003$ & $+0.84$ & --- & PASS\tnote{f} \\
\dev{ibm\_kingston} & route1\_idle & 1 & 0.686 & $0.109 \pm 0.003$ & $-0.66$ & --- & FAIL\tnote{f} \\
\dev{ibm\_kingston} & route3\_rerun & 1 & 0.830 & $0.061 \pm 0.013$ & $+0.63$ & --- & PASS\tnote{f} \\
\dev{ibm\_kingston} & route1\_idle\_dd & 1 & 0.721 & $0.022 \pm 0.004$ & $+0.20$ & --- & FAIL\tnote{g} \\
\dev{ibm\_kingston} & route3\_dd & 1 & 0.715 & $0.042 \pm 0.012$ & $+0.39$ & --- & FAIL\tnote{g} \\
\dev{ibm\_kingston} & route3\_dd\_8 & 1 & 0.769 & $0.073 \pm 0.013$ & $+0.69$ & --- & PASS\tnote{h} \\
\dev{ibm\_marrakesh} & marrakesh6 & 1 & 0.669 & $0.114 \pm 0.004$ & $+0.97$ & --- & PASS\tnote{i} \\
\bottomrule
\end{tabular}
\begin{tablenotes}\footnotesize
\item[a] Inverted anisotropy, traced to a defective hub qubit (physical qubit 23); Sec.~\ref{sec:diagnosis}.
\item[b] Yield level affected by a $t = 0$ layout artefact (zero-step circuit placed on a misreading physical
qubit); shape valid; superseded for the level by the pinned-layout run. Kept as the record of the correction.
\item[c] Pinned layout; the level and $\Vfit$ we quote for \dev{ibm\_kingston}. $\Vexact = 0.0668$ on the
10 hardware angles; the Trotter-limited reference for the 4-interval time grid is 0.098.
\item[d] Same device four weeks later, layout avoiding qubit 23: the inversion is gone.
\item[e] Post-selected route, 16 mid-circuit measure-and-reset cycles; decode validated; Sec.~\ref{sec:results}.
\item[f] Same-day controls on the route-3 qubits: route 1; route 1 with the measurement cycles replaced by
4.4\,\textmu s idle delays; route 3 rerun 40 minutes after row e.
\item[g] The idle control and route 3 with an X--X echo inside every idle window: the inversion is gone, the
contrast is not back (route1\_idle\_dd fails the detection criterion, route3\_dd the shape criterion).
\item[h] Route 3 at 8 Trotter steps (8 checks, 110 CZ) with the echo during every check; reference 0.094.
\item[i] Third processor, 6 angles (the last 29\,s of quota), transpiler-chosen layout pinned for the run. The
visibility is normalised by the level, which contributes to its exceeding the reference (0.091 for these 6 angles)
at a level of 0.67.
\end{tablenotes}
\end{threeparttable}
\end{table}

\section{Hardware}
\label{sec:hardware}

\subsection{Protocol}
\label{sec:protocol}

Route 1, 16 steps, 10 angles, 4 nuclear configurations, 4 grid times after $t = 0$, 800--1200 shots per circuit,
200--600 circuits per run, submitted as batches to IBM Quantum under the Open Plan (about 70\,s of QPU time per 200
circuits). One physical layout is pinned for every circuit of a run; the first run did not do this and the
consequence is reported below rather than removed. The coarse time grid has a price: without any noise these
circuits give $\Vfit = 0.098$ (route 1, 16 steps) and 0.094 (route 3, 8 steps), not the exact 0.067, because
$p_S(t)$ is interpolated linearly over intervals of two lifetimes. Noise lowers $\Vfit$ from there, so a hardware
value close to 0.067 is partly a cancellation of two errors and must not be read as agreement with the exact
visibility. We quote the exact value for orientation and judge by the reference. Devices: \dev{ibm\_kingston}, \dev{ibm\_fez} and
\dev{ibm\_marrakesh} (Heron r2, 156 qubits). Four runs were made on 25 October 2026, eleven on 22 November 2026 (a
rerun on \dev{ibm\_fez} with a layout that avoids the qubit diagnosed below, the first hardware run of route 3,
three same-day controls for it, two dynamically decoupled variants, a decoupled 8-step route-3 run, and three
test--retest repeats) and one on 23 November 2026 on \dev{ibm\_marrakesh} with 6 angles, the last of the quota.
The whole programme used 1~143\,s of QPU time, including 24\,s of randomised benchmarking
(Appendix~\ref{app:calibration}).

\subsection{Results}
\label{sec:results}

\begin{figure}[tbp]
\centering
\includegraphics[width=\textwidth]{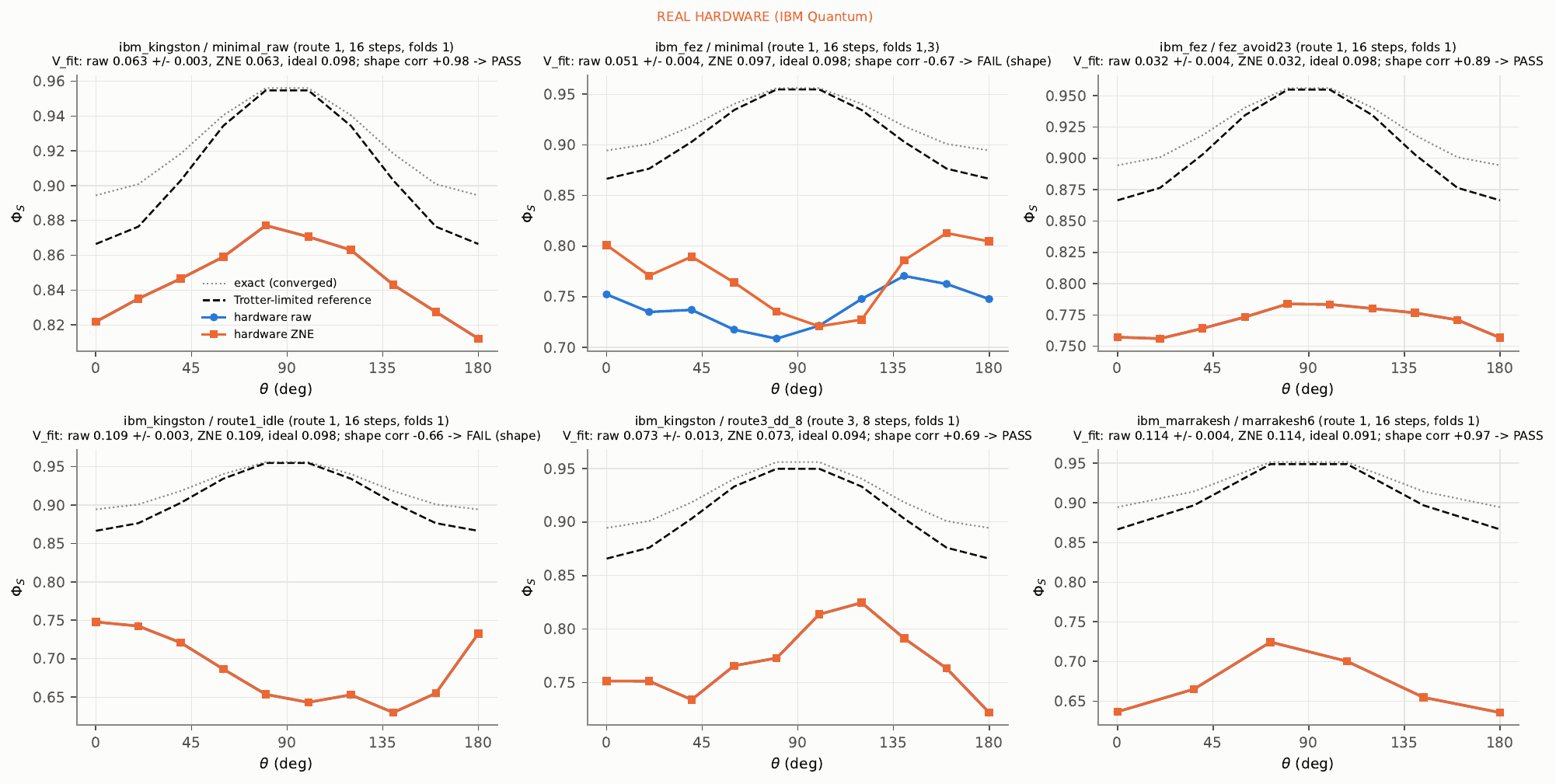}
\caption{Hardware yield curves (each panel names the device, run, route and step count, and states the
verdict), with the exact and Trotter-limited reference curves. Top row: \dev{ibm\_kingston} route 1 with the
pinned layout (PASS); \dev{ibm\_fez} first run (inverted, FAIL); \dev{ibm\_fez} rerun avoiding qubit 23 (PASS).
Bottom row: route 1 with the measurement cycles replaced by idle delays on the route-3 qubits (inverted, FAIL);
route 3 at 8 steps with dynamical decoupling (PASS); \dev{ibm\_marrakesh} with 6 angles (PASS). Every run,
including the controls, repeats and ZNE folds, is in Fig.~\ref{fig:hardware_all}. Only the first \dev{ibm\_fez} run has
ZNE data here; in the other panels the curve labelled ZNE is the raw curve.}
\label{fig:hardware}
\end{figure}

Table~\ref{tab:scores} (hardware rows) and Fig.~\ref{fig:hardware} give the yield curves and scores; Fig.~\ref{fig:hardware}
shows six representative runs and Appendix~\ref{app:allcurves} all sixteen.

\paragraph{\dev{ibm\_kingston}.}
With a pinned layout the raw yield level is 0.846 (Trotter-limited reference 0.87--0.95),
$\Vfit = 0.063 \pm 0.003$ (64\,\% of the reference 0.098; exact 0.067), shape correlation $+0.98$: PASS. Two earlier runs on the same device reproduced the shape (correlations $+0.81$ and $+0.95$) at a level of
0.45, which we traced to the zero-step circuit (preparation and its inverse cancel, no two-qubit gates) having
been placed by the transpiler on a different physical qubit, one that read $|0\rangle$ as 1 in 72\,\% of shots;
with the exponential kernel the $t = 0$ point carries most of the yield weight. The rows are kept in
Table~\ref{tab:scores} with that annotation. Repeating the pinned-layout run on the same qubits four weeks
later gives level 0.846 again, $\Vfit = 0.064 \pm 0.003$ and shape correlation $+0.99$ (Table~\ref{tab:retest}).

\begin{table}[tbp]
\centering
\caption{Test--retest of the two configurations that were repeated: same circuits, same pinned physical
qubits. Spreads are standard deviations over runs; the single-run shot-noise sd of $\Vfit$ is 0.003 (route 1) and 0.013 (route 3, post-selected).}
\label{tab:retest}
\footnotesize
\setlength{\tabcolsep}{4pt}
\begin{tabular}{p{3.6cm}cccccc}
\toprule
configuration (\dev{ibm\_kingston}) & dates & runs & level & $\Vfit$ & shape corr. & PASS \\
\midrule
route 1, 16 steps, qubits 122/123/124/136 & Oct 25, Nov 22 & 2 & 0.846, 0.846 & 0.063, 0.064 & $+0.98$, $+0.99$ & 2/2 \\
route 3, 8 steps, DD, qubits 67/68/57/66, ancilla 59 & Nov 22 & 3 & $0.78 \pm 0.01$ & $0.069 \pm 0.004$ & $0.68 \pm 0.05$ & 3/3 \\
\bottomrule
\end{tabular}
\end{table}

\paragraph{\dev{ibm\_marrakesh}.}
A third processor, run once with 6 angles on a transpiler-chosen pinned layout (qubits 87, 86, 88, 97):
level 0.67, $\Vfit = 0.114 \pm 0.004$, shape correlation $+0.97$: PASS at the first attempt. The level is
lower than \dev{ibm\_kingston}'s, and the normalised visibility higher than the reference (0.091 for 6 angles), which the
sign-aware verdict does not penalise. Randomised benchmarking on the same qubits a few minutes later
(Table~\ref{tab:rb}) gives per-CZ errors of $3.8$--$6.5\times10^{-3}$, two to three times the calibration values,
so on this device the calibration was optimistic and the benchmark still passed: a 194-CZ circuit at
$5\times10^{-3}$ per gate keeps about 40\,\% of its coherent signal, enough for the shape.

\paragraph{\dev{ibm\_fez}.}
Level 0.74, $\Vfit = 0.051 \pm 0.004$, but the curve is inverted (dip at 80--100$^\circ$, shape correlation
$-0.67$, $\Vfit$ about $14\sigma$ from zero): FAIL. ZNE with folds 1 and 3 moves the magnitude onto the reference (0.097) while
leaving the sign wrong. Four weeks later, with the same circuits on a layout that excludes the qubit identified
in Sec.~\ref{sec:diagnosis}, the same device gives level 0.77, $\Vfit = 0.032 \pm 0.004$ and shape correlation
$+0.89$: PASS. The visibility is a third of the reference, consistent with this layout decohering more
strongly than \dev{ibm\_kingston}'s, which the shape criterion tolerates.

\paragraph{Route 3 on \dev{ibm\_kingston}.}
The post-selected route (16 mid-circuit measure-and-reset cycles on one ancilla, 206 CZ, scheduled duration
71\,\textmu s against 25\,\textmu s for route 1) was run with 800 shots. Level 0.75, $\Vfit = 0.082 \pm 0.014$,
shape correlation $-0.48$: FAIL, inverted. The decode of the ancilla and electron bits was validated by
running the stored transpiled circuits on a noise-free simulator (correlation $+0.96$ with the reference); at
800 shots the shape correlation of an ideal device has mean 0.92 and standard deviation 0.045, so shot noise
cannot produce a negative value; the incoherent FakeKingston model keeps the right shape ($+0.86$); and the
ancilla fires at the designed rate (kept fraction 0.139 at $t_4$ against 0.135). The fault is in the singlet
probability of the kept shots, already after four checks, where the configuration-averaged curve breaks the mirror symmetry
(largest difference between $\theta$ and $\pi-\theta$ 0.28, against 0.02 for route 1 with the pinned layout) and depends on the nuclear configuration. For $k_S = k_T$ the transpiled route-3
circuit is route 1's unitary with the measure-and-reset cycles interleaved on an ancilla two couplers away, so
the system qubits differ from route 1 only in what happens while they idle.

Three controls were run 40 minutes later on the same four qubits (Table~\ref{tab:scores}). Route 1 on these
qubits passes (correlation $+0.84$, level 0.83): the qubits are sound for gates, and randomised benchmarking on
them the same day confirms it (Appendix~\ref{app:calibration}, Table~\ref{tab:rb}). Route 1 on the route-3
schedule with each measurement cycle replaced by a 4.4\,\textmu s idle delay on every qubit, and no mid-circuit
measurement at all, fails exactly as route 3 did (correlation $-0.66$, level 0.69). A rerun of route 3 itself
passes marginally (correlation $+0.63$). Idle time, not the measurement, inverts the anisotropy on these
qubits, and the effect is not stationary over an hour. It is not relaxation: the FakeKingston model, which
applies $T_1$ and $T_2$ during the delays, keeps the shape of the idle circuits ($+0.995$). It is also not a
fixed unitary per idle window: one $Z$ rotation per qubit per window fits the idle run only at the first
grid time, and the same fit applied to the passing control finds angles of similar size, so the model is
absorbing noise. The data are consistent with a slowly varying coherent phase error during idle, from
frequency drift, a two-level system or a spectator coupling, of the kind that dynamical decoupling removes.
Repeating both circuits with an X--X echo inside every idle window confirms this: the inversion disappears
(correlation $+0.20$ for the idle control, $+0.39$ for route 3) but the contrast does not return ($\Vfit$
0.022 and 0.042, levels 0.72), so both still fail, now on shape rather than on sign. The
incoherent FakeKingston model predicts correlations above 0.75 at level 0.81 for the same decoupled circuits;
the remaining loss comes from noise during about 70\,\textmu s of refocused idle that a single echo per window
does not remove, and at 16 checks it costs most of the angular signal. Halving the depth settles it: route 3 with 8 Trotter steps (8 checks, 110 CZ; the convergence gate is
passed at 8 steps for this route) and the same echo during every check passes on the same qubits, with level
0.77, $\Vfit = 0.073 \pm 0.013$ (reference 0.094, exact 0.067) and shape correlation $+0.69$. This is the first pass of a
non-unitary route in this study, and the recipe it implies is simple: decouple during every ancilla
cycle and keep the number of checks at the convergence minimum. Two repeats on the same qubits the same day
pass as well (Table~\ref{tab:retest}): over three runs $\Vfit = 0.069 \pm 0.004$, shape correlation
$0.68 \pm 0.05$, level $0.78 \pm 0.01$. For the benchmark the point is the same as on
\dev{ibm\_fez}: four qubits that pass route 1 fail route 1 plus idle time, at a yield level of 0.69 that would
raise no flag, and the verdict catches it in one application-level measurement. Route 3 remains shot-hungry:
2\,\% of shots survive to the third grid time.

\subsection{Diagnosis of the inversion}
\label{sec:diagnosis}

Six independent observations locate the fault.
(i) Replaying the identical transpiled circuits on the FakeFez noise model (incoherent: depolarising, thermal
relaxation, readout) gives the correct shape (correlation $+0.999$) at level 0.85; the incoherent errors in that
model do not invert the curve.
(ii) Readout confusion is not the cause. Applied to the noise-free circuits, a 24\,\% misassignment of either
electron qubit, the largest error we measured on the hub (observation v), leaves the shape correlation above 0.98;
inversion needs rates of about 50\,\% or more.
(iii) The \dev{ibm\_fez} curves of the four nuclear configurations differ from their own mirror images by up to 0.19,
0.06, 0.14 and 0.13, against at most 0.03 for the ideal circuits, and the inversion is confined to the early time
points ($r = -0.74$ at $t_4$, $+0.95$ at $t_{16}$). Among static one-qubit and $ZZ$ terms added to every Trotter
step, only an $X$-type rotation on the hub electron qubit $\mathbf{S}_1$ of about 0.3\,rad per step reproduces all
three signatures: the inverted average, the early inversion and the pattern over configurations (per-configuration
shape correlation 0.93, residual 0.018 against 0.050 without a model). Such a rotation respects the mirror symmetry
(Sec.~\ref{sec:symnoise}), so the symmetry test alone would not have found it.
(iv) A direct crosstalk test, idling the hub qubit while its three neighbours received up to 512 pulses, showed
no effect (maximum deviation 0.024 at $\sigma = 0.045$).
(v) A pulse-accumulation test on the hub qubit itself found it reading $|0\rangle$ wrongly 24\,\% of the time
at zero depth (calibration data: 0.6\,\%), with a $-0.15$ offset in $\langle X\rangle$ and a coherent rotation
of about 6\,mrad per pulse; the same qubit had read 0.73 two hours earlier, and a control qubit on the same
device read 0.998.
(vi) The 16-step circuit places 258 single-qubit pulses and 194 CZ on that qubit, so the measured single-qubit
error accounts for about a third of the fitted 0.3\,rad per step, the remainder being consistent with coherent
two-qubit errors on the same qubit and its anomalous initialisation. The hub qubit was defective during the
run.

The result is the central observation of this paper. Ranked by yield level or by the device's calibration sheet,
\dev{ibm\_fez} is a working device with moderate decoherence. Ranked by
whether it reproduced the physics, it fails, and the failure is a wrong-signed answer rather than a weak one.
The sign-aware verdict detects this in a single application-level measurement without knowing in advance which
qubit to suspect, and the rerun without that qubit (Sec.~\ref{sec:results}) closes the inference: same device,
same circuits, one qubit swapped out, correct sign.

\section{Scaling}
\label{sec:scaling}

\begin{figure}[tbp]
\centering
\includegraphics[width=\textwidth]{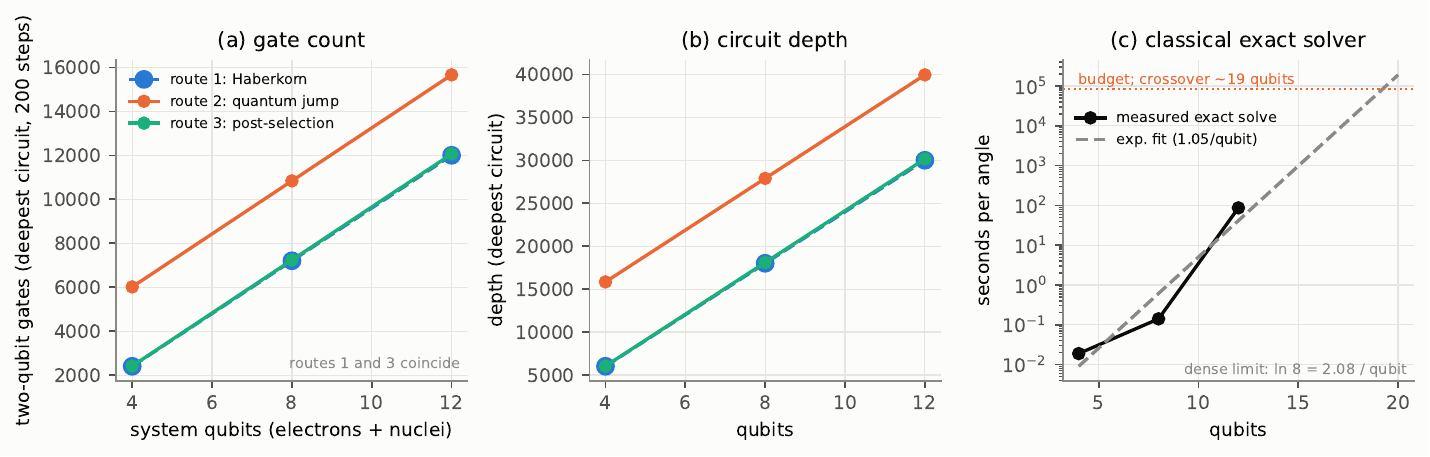}
\caption{Scaling: two-qubit gates and depth of the deepest circuit versus qubit number for the three routes,
and exact-solver time per angle with the extrapolated classical crossover.}
\label{fig:scaling}
\end{figure}

Repeating the convergence gate with 6 and 10 nuclei (8 and 12 qubits; extra nuclei are placeholders with
geometrically decreasing couplings), all three routes pass at 200 steps on 64 sampled nuclear configurations
(errors below $10^{-4}$ in $V$). The deepest route-1 circuit grows from 2\,402 to 7\,202 to 12\,002 two-qubit
gates (depth 6\,010 to 30\,010) at 200 steps; route 2 from 6\,014 to 15\,662. The exact reference costs 0.02,
0.14 and 87\,s per angle; a fit of $\log t$ against qubit number (slope 1.05 per qubit, below the dense
asymptote $\ln 8 = 2.08$) puts the one-day crossover near 19 qubits. That is an extrapolation from three points, two of them
too small to show the asymptotic cost, so the binding limit is the 120\,GB memory bound of the dense solver, near
16 qubits; the family has a classical reference up to about that size (Fig.~\ref{fig:scaling}).

\section{Discussion}
\label{sec:discussion}

\paragraph{What the benchmark measures.}
The score isolates one physical prediction, the angular contrast of a two-qubit observable, and the verdict
demands its symmetry and sign. This makes it more forgiving than state fidelity, by a factor of about three in
the noise level at which it halves (Sec.~\ref{sec:noise}), and at the same time stricter in one specific way: an
error that preserves purity but inverts the angular dependence fails it outright (Sec.~\ref{sec:hardware}). We regard both
properties as features. A benchmark that a NISQ device cannot pass teaches little; one that a device passes
while returning the wrong physics teaches the wrong thing.

\paragraph{Limitations.}
The regime is scaled: a lifetime of 5.7\,ns and a field of 2\,mT are far from cryptochrome's microsecond
lifetime and 50\,\textmu T field, and the biological claim is not ours to make here; the next paragraph and
Table~\ref{tab:roadmap} quantify the distance. Route 1 has been run on three processors of one generation with 800--1200 shots (once on the third), on a 4-interval time grid that is itself not
converged in $\Vfit$ (Sec.~\ref{sec:protocol}); route 3 on one processor,
where it passes only at 8 checks with dynamical decoupling, so the hardware evidence for the non-unitary routes
is one configuration that passed three times plus the chain of failures that led to it (Sec.~\ref{sec:results}); route 2 has not been
run on hardware. Test--retest statistics exist for two configurations only (Table~\ref{tab:retest}), both reproducible
within the single-run shot noise; the non-stationarity of the idle-time error rests on two route-3 runs 40
minutes apart and has not been sampled as a time series. The mitigation study on noise models uses a
simplified PEC model and its significance is shot-limited; on hardware the only mitigation applied is partial-fold
ZNE and the readout correction of Appendix~\ref{app:calibration}, which changes no verdict. Pauli--Lindblad
noise learning with probabilistic error cancellation and twirled readout mitigation \cite{vandenBerg2023,vandenBerg2022}
are implemented for the route-1 observable but have not yet been run (Sec.~\ref{sec:repro}). The fez diagnosis is an inference from
exclusion and two post-hoc measurements on an unstable qubit, confirmed by a rerun without that qubit four
weeks later rather than by a simultaneous observation. The sign-aware criterion was introduced after the first
fez run, for reasons we state in Sec.~\ref{sec:verdict}.

\paragraph{Distance to the biological regime.}
Table~\ref{tab:roadmap} puts the benchmark regime next to the current atomistic model of the European robin's
cryptochrome 4 radical pair, FAD$^{\bullet-}$--TrpH$^{\bullet+}$ with fourteen hyperfine-coupled nuclei and
time-averaged tensors from molecular dynamics \cite{Benjamin2025}. Three gaps separate them, and all three
are quantified by quantities this paper defines. The dimensionless ratio $x = A_{zz}/k$ grows from 1 to about
300 (the FAD N5 tensor, $A_{zz} = 1.72$\,mT, against a 1\,\textmu s lifetime), and the regime scan
(Appendix~\ref{app:regime}) shows the converged first-order step count growing roughly as $16x$, so the time
integration alone costs about $5\times10^{3}$ Trotter steps instead of 16. The spin system grows from two
nuclei to fourteen (three $^{14}$N, two qubits each, and eleven $^{1}$H), nineteen qubits instead of four,
and with nine two-body Pauli terms per anisotropic tensor the two-qubit gate count per step grows from about 12
to a few hundred, so the circuit grows by three to four orders of magnitude to $\sim 10^{6}$ two-qubit gates. And
the signal shrinks: at 50\,\textmu T the angular contrast of the singlet yield is of order $10^{-4}$
\cite{Benjamin2025} instead of the $0.06$ of the benchmark, so resolving it at $3\sigma$ needs of order
$10^{8}$--$10^{9}$ shots per angle instead of $10^{3}$. None of these gaps is closed by better gates alone; the
last one is a property of the physics at geomagnetic field and is why the compass question is a sensing
problem before it is a simulation problem. The benchmark family of Sec.~\ref{sec:regime} interpolates between
the two columns in $x$ and $y$ and in the number of nuclei, and that is the path we propose for tracking
progress: the same score and verdict, applied at the largest $(x, n)$ a device passes.

\begin{table}[tbp]
\centering
\caption{The benchmark regime against the cryptochrome-4 radical pair of \cite{Benjamin2025}. Shot and gate
counts are order-of-magnitude estimates under the assumptions in the text (first-order Trotter steps scaling
as $16x$; nine two-qubit rotations per anisotropic hyperfine tensor and per dipolar tensor; $3\sigma$
detection of the angular contrast with binomial shot noise).}
\label{tab:roadmap}
\footnotesize
\begin{tabular}{lcc}
\toprule
 & benchmark (this work) & ErCRY4a model \cite{Benjamin2025} \\
\midrule
field $B$ & 2\,mT & 50\,\textmu T \\
lifetime $1/k$ & 5.7\,ns & $\sim 1$\,\textmu s \\
$x = A_{zz}/k$, $y = \omega/A_{zz}$ & 1, 2 & $\sim 300$, $0.03$ \\
nuclei (qubits) & 2 (4) & 14 (19) \\
angular contrast of $\PhiS$ & $0.06$ & $\sim 10^{-4}$ \\
converged first-order Trotter steps & 16 & $\sim 5 \times 10^{3}$ \\
two-qubit gates, route 1 & 194 & $\sim 10^{6}$ \\
shots per angle for $3\sigma$ detection & $\sim 10^{3}$ & $\sim 10^{8}$--$10^{9}$ \\
\bottomrule
\end{tabular}
\end{table}

\paragraph{Outlook.}
The protocol costs about one minute of QPU time per device and could serve as a routine open-system check
alongside randomised benchmarking. Extending it to realistic parameters requires either deeper circuits than
current devices support or a different treatment of the time integration (for instance a truncated-window
visibility, which our estimator already supports); extending it to 12 and more qubits requires only the
nuclear-configuration sampling we already use. The idle-time error that changed within an hour
(Sec.~\ref{sec:results}) calls for repeated runs over time. On such records, methods that infer time-dependent
dissipation rates from time series of observables \cite{Chen2025} could help to separate a drifting dissipative
part from the coherent part.

\section{Reproducibility}
\label{sec:repro}

The code, the measured counts of all 16 hardware runs and the transpiled circuits that were submitted are available at
\url{https://github.com/ChiShengChen/radical-pair-benchmark} (code BSD-3-Clause, data CC BY 4.0). The repository
contains the exact solvers, the circuits of the three routes, the stored results of every simulation stage with their
automatic checks, the job identifiers of every hardware run, and the scripts that regenerate every figure.
The module \texttt{rpbench.hardware.score} recomputes every hardware score from the counts, and its option
\texttt{-{}-check} compares them with the stored values reported here; \texttt{run\_pipeline.py} re-runs the
simulations. In \texttt{rpbench/hardware},
\texttt{calibration.py} applies the readout correction of Appendix~\ref{app:calibration}, \texttt{coherent\_fit.py}
repeats the comparison of coherent errors in Sec.~\ref{sec:diagnosis}, \texttt{mirror\_asymmetry.py} produces
Tables~\ref{tab:coherent} and~\ref{tab:asym}, and \texttt{replay.py} runs the submitted circuits on a device noise model.

Two things cannot be regenerated. The raw counts of the randomised-benchmarking, crosstalk and pulse-accumulation jobs
were not kept, only the survival probabilities and expectation values derived from them; and the rotation fits to the
idle-control runs (Sec.~\ref{sec:results}) are included as results without the script that made them.

The repository also holds configurations that have not run on hardware: 8-qubit circuits (\texttt{route1\_8q}, 872 CZ
at 16 steps; 440 CZ at 8 steps; both pass on the Kingston noise model), and route-1 circuits for the IBM Estimator
primitive with Pauli twirling, twirled readout-error extinction, gate-folding ZNE and Pauli--Lindblad PEC
\cite{vandenBerg2022,vandenBerg2023}, checked on a noise-free estimator.

\section*{Use of AI tools}
Claude (Anthropic), used as a coding agent, wrote most of the code, ran the simulations and analyses, prepared and
submitted the hardware jobs, and drafted the text of this paper. The drawing of the bird and its brain in
Fig.~\ref{fig:overview}(a) was made with OpenAI's image generator. The author chose the topic, approved the parameter
regime, the reframing of the main claim after the original hypothesis was rejected, and the hardware programme, and
takes full responsibility for the content.

\section*{Acknowledgements}
We acknowledge the use of IBM Quantum services (Open Plan) for this work. The views expressed are those of the
author and do not reflect the official policy or position of IBM or the IBM Quantum team.

\bibliographystyle{unsrtnat}
\bibliography{refs}

\appendix
\section{Regime feasibility scan}
\label{app:regime}

Table~\ref{tab:regime} is the scan that preceded the choice of the benchmark regime (Sec.~\ref{sec:regime}).
Base topology and tensors are those of the benchmark model; $k_S = k_T = A_{zz}/x$ and $B = y\,A_{zz}/\gamma_e$.
Convergence means $|V_n - \Vexact| < 0.005$ and maximum curve error $< 0.005$, with $n$ taken from
$\{8, 12, 16, 24, 32, 48, 64, 96, 128\}$; ``--'' means not converged within 128 steps. Physically $x$ is the
number of hyperfine oscillations per lifetime (over $2\pi$) and $y$ the Zeeman-to-hyperfine ratio
($y \approx 0.03$ is geomagnetic for a 1.7\,mT tensor). The row $x = 1$, $y = 2$ is the adopted regime.

\begin{table}[htbp]
\centering
\caption{Regime scan: converged Trotter step counts $n$ (first order/second order) for routes 1 and 2, and
the two-qubit gate count of the converged second-order route-1 circuit. The adopted regime is in bold.}
\label{tab:regime}
\footnotesize
\setlength{\tabcolsep}{4pt}
\begin{tabular}{cccccccc}
\toprule
$x$ & $y$ & $k$ (\us$^{-1}$) & $B$ (mT) & $\Vexact$ & $n$, route 1 & $n$, route 2 & 2q gates, route 1 \\
\midrule
0.5 & 0.1  & 352.2 & 0.100 & 0.0001 & 8/8 & 8/8 & 178 \\
0.5 & 0.25 & 352.2 & 0.250 & 0.0003 & 8/8 & 8/8 & 178 \\
0.5 & 0.5  & 352.2 & 0.500 & 0.0013 & 8/8 & 8/8 & 178 \\
0.5 & 1    & 352.2 & 1.000 & 0.0048 & 8/8 & 8/8 & 178 \\
0.5 & 2    & 352.2 & 2.000 & 0.0133 & 8/8 & 8/8 & 178 \\
1   & 0.1  & 176.1 & 0.100 & 0.0002 & 12/12 & 12/12 & 266 \\
1   & 0.25 & 176.1 & 0.250 & 0.0018 & 12/12 & 12/12 & 266 \\
1   & 0.5  & 176.1 & 0.500 & 0.0093 & 12/12 & 12/12 & 266 \\
1   & 1    & 176.1 & 1.000 & 0.0352 & 16/16 & 8/12 & 354 \\
\textbf{1} & \textbf{2} & 176.1 & 2.000 & 0.0691 & 16/16 & 12/12 & 354 \\
1.5 & 0.1  & 117.4 & 0.100 & 0.0002 & 16/16 & 12/12 & 354 \\
1.5 & 0.25 & 117.4 & 0.250 & 0.0013 & 16/16 & 12/12 & 354 \\
1.5 & 0.5  & 117.4 & 0.500 & 0.0213 & 16/16 & 12/16 & 354 \\
1.5 & 1    & 117.4 & 1.000 & 0.0819 & 24/24 & 12/16 & 530 \\
1.5 & 2    & 117.4 & 2.000 & 0.1364 & 24/24 & 24/16 & 530 \\
2   & 0.1  & 88.0 & 0.100 & 0.0023 & 24/24 & 12/16 & 530 \\
2   & 0.25 & 88.0 & 0.250 & 0.0042 & 24/24 & 12/16 & 530 \\
2   & 0.5  & 88.0 & 0.500 & 0.0335 & 24/24 & 12/16 & 530 \\
2   & 1    & 88.0 & 1.000 & 0.1279 & 24/24 & 24/24 & 530 \\
2   & 2    & 88.0 & 2.000 & 0.1957 & 24/32 & 48/24 & 706 \\
3   & 0.1  & 58.7 & 0.100 & 0.0128 & 24/24 & 16/16 & 530 \\
3   & 0.25 & 58.7 & 0.250 & 0.0296 & 24/24 & 16/24 & 530 \\
3   & 0.5  & 58.7 & 0.500 & 0.0547 & 32/32 & 24/24 & 706 \\
3   & 1    & 58.7 & 1.000 & 0.1968 & 32/32 & 32/32 & 706 \\
3   & 2    & 58.7 & 2.000 & 0.2757 & 64/64 & 64/48 & 1410 \\
4.5 & 0.1  & 39.1 & 0.100 & 0.0420 & 24/24 & 24/24 & 530 \\
4.5 & 0.25 & 39.1 & 0.250 & 0.0886 & 32/32 & 16/24 & 706 \\
4.5 & 0.5  & 39.1 & 0.500 & 0.0767 & 48/48 & 48/32 & 1058 \\
4.5 & 1    & 39.1 & 1.000 & 0.2512 & 48/48 & 48/48 & 1058 \\
4.5 & 2    & 39.1 & 2.000 & 0.3223 & 96/96 & 128/96 & 2114 \\
9   & 0.1  & 19.6 & 0.100 & 0.1637 & 32/32 & 32/32 & 706 \\
9   & 0.25 & 19.6 & 0.250 & 0.2325 & 64/64 & 24/64 & 1410 \\
9   & 0.5  & 19.6 & 0.500 & 0.1051 & 96/96 & 96/96 & 2114 \\
9   & 1    & 19.6 & 1.000 & 0.2845 & 128/128 & 128/128 & 2818 \\
9   & 2    & 19.6 & 2.000 & 0.2944 & --/-- & --/-- & -- \\
\bottomrule
\end{tabular}
\end{table}

\section{All hardware yield curves}
\label{app:allcurves}

\begin{figure}[htbp]
\centering
\includegraphics[width=\textwidth]{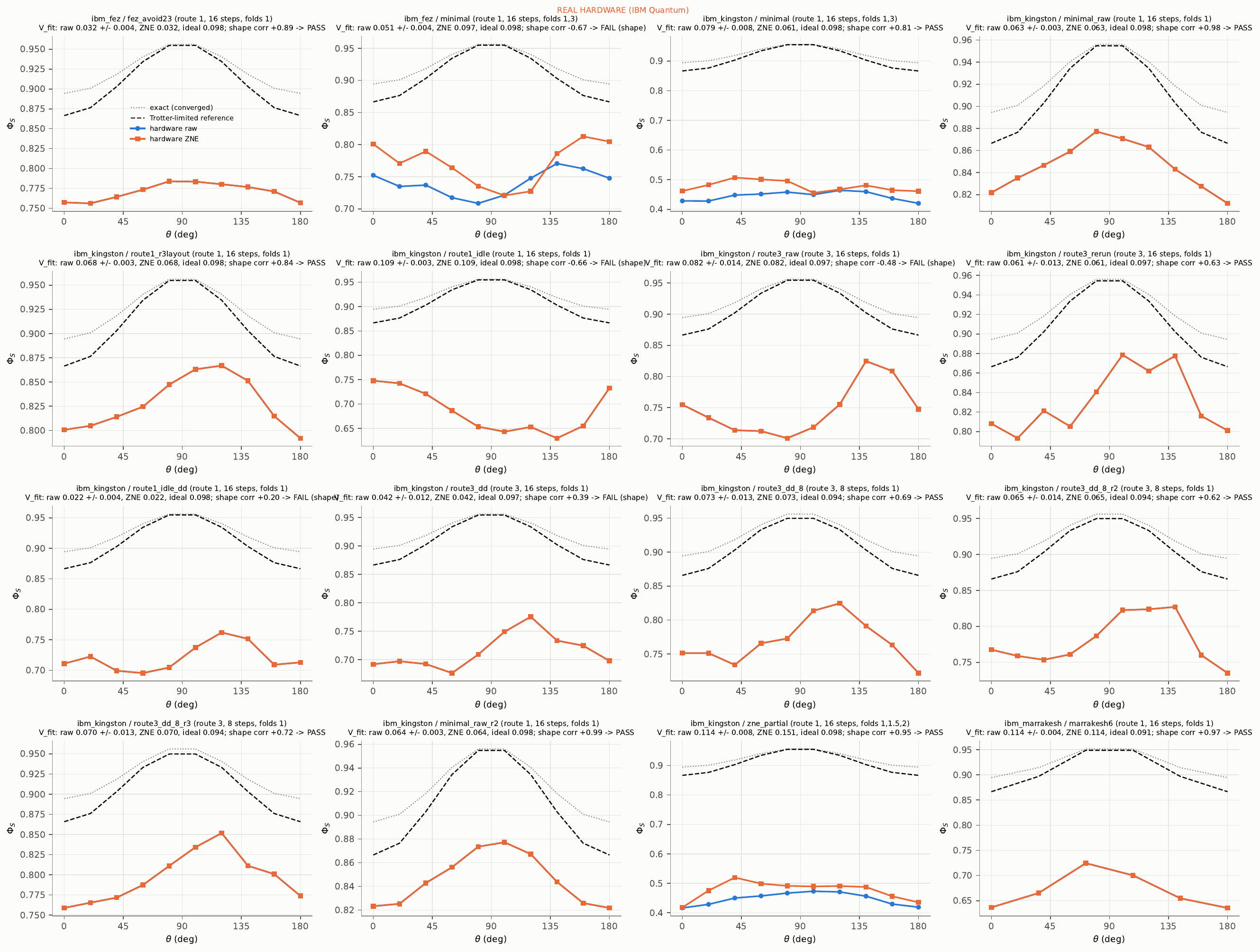}
\caption{All sixteen hardware runs: raw and ZNE yield curves against the exact and Trotter-limited references;
each panel states device, run, route, step count, folds, scores and verdict. In panels with a single fold the curve
labelled ZNE is the raw curve. Order: \dev{ibm\_fez} rerun
avoiding qubit 23, \dev{ibm\_fez} first run, \dev{ibm\_kingston} first run, pinned layout, route 1 on the
route-3 qubits, idle control, route 3 first run, route 3 rerun, decoupled idle control, decoupled route 3,
route 3 at 8 steps with decoupling and its two repeats, pinned-layout repeat four weeks later, partial folds,
\dev{ibm\_marrakesh}.}
\label{fig:hardware_all}
\end{figure}

Figure~\ref{fig:hardware_all} shows every hardware run of Table~\ref{tab:scores}, including the two early
\dev{ibm\_kingston} runs with the $t=0$ layout artefact, the ZNE folds, the same-day controls, the decoupled
variants and the test--retest repeats.

\section{Same-day calibration and readout correction}
\label{app:calibration}

\begin{figure}[tbp]
\centering
\includegraphics[width=\textwidth]{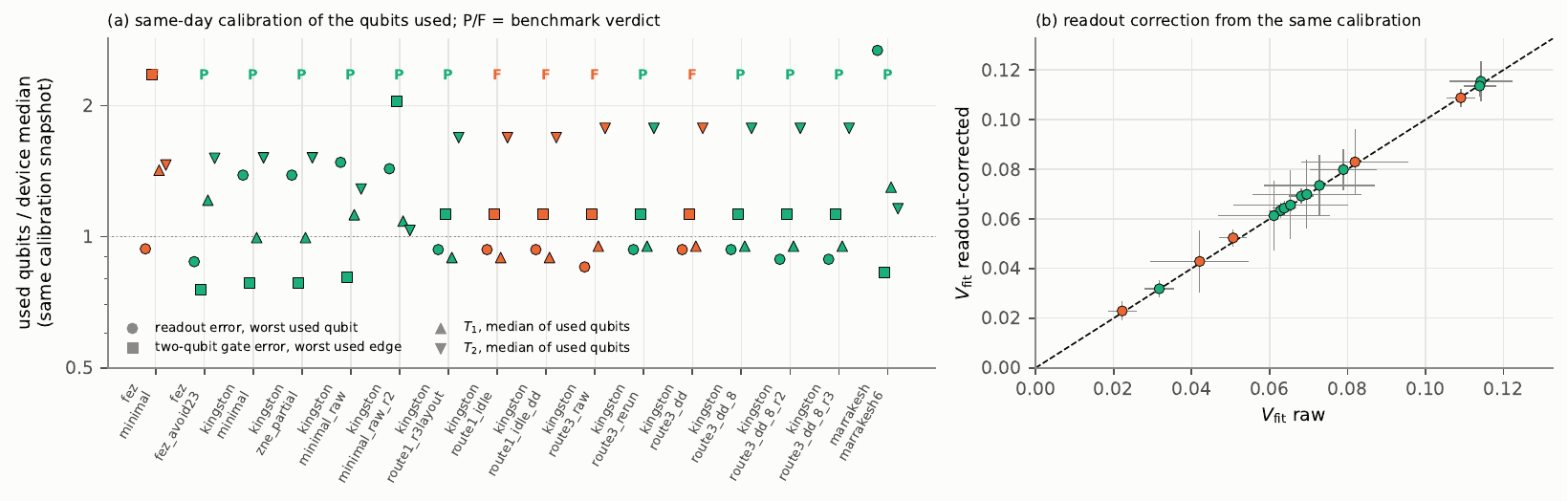}
\caption{(a) Same-day calibration of the qubits each run used, as the ratio to the device median at the same
snapshot: worst used readout error, worst used two-qubit gate error, median $T_1$ and $T_2$ of the used qubits.
Colour and the letter above each column give the benchmark verdict. (b) $\Vfit$ after the tensor-product readout
correction from the same snapshot against the raw value; error bars are the count-level shot-noise sd.}
\label{fig:calibration}
\end{figure}

IBM keeps the calibration history of each processor, so the snapshot in force when a job was submitted can
be retrieved afterwards. Table~\ref{tab:calibration} lists, for every hardware run, the calibration values of
the physical qubits and couplers its deepest circuit used, next to the device-wide medians of the same
snapshot (Fig.~\ref{fig:calibration}a). Two observations matter for the benchmark. First, no run used
qubits that the calibration flagged: used readout errors are 0.6--0.8\,\% against device medians of about
1\,\%, used two-qubit errors are at or below the device median except for the first \dev{ibm\_fez} layout,
whose worst coupler (at qubit 23) sat at $2.3\times$ the median, 0.58\,\% against 0.25\,\%, with a readout
error of 0.7\,\%, nothing that predicts the 24\,\% misassignment measured at zero depth
(Sec.~\ref{sec:diagnosis}). Second, the passing and failing runs are not separated by any of the four
quantities: the kingston runs that fail (idle control, route 3 at 16 checks) used the same qubits, at the same
snapshot, as the controls that pass.

The same snapshot gives each used qubit's assignment matrix, and inverting it per measured qubit (the
tensor-product readout correction, the first step of any readout mitigation \cite{Nation2021}) is a
post-processing step that costs no quota. Applied to the stored counts of every circuit, including the
mid-circuit ancilla measurements of route 3, it moves the yield levels by at most 0.009 and $\Vfit$ by at most
0.002, and changes no shape correlation and no verdict (Fig.~\ref{fig:calibration}b). This is expected from
Sec.~\ref{sec:diagnosis}: readout confusion inverts the anisotropy only at rates of about 50\,\% or more, and
at the 1\,\% level it barely moves the score.

Finally, we measured the standard metric ourselves on the qubits of the idle-time failure, on the same day.
Nine hours after the idle control inverted the anisotropy (and after one recalibration), standard Clifford
randomised benchmarking \cite{Magesan2011} on qubits 67, 68, 57, 66 and 59 and on the three couplers used
(sequence lengths up to 192 single-qubit and 64 two-qubit Cliffords, 500 shots, 75 circuits, 12\,s of QPU
time) gives the per-gate errors of Table~\ref{tab:rb}, all within a factor 1.3 of the calibration values and
all at or below the device medians: $1.6$--$3.6\times10^{-4}$ per single-qubit pulse and
$1.3$--$1.8\times10^{-3}$ per CZ. By every standard metric these are good qubits. The same four qubits pass
route 1 and fail route 1 with 70\,\textmu s of idle time inserted (Table~\ref{tab:scores}); the benchmark
sees what RB, which has no idle windows, does not probe. The same measurement on the \dev{ibm\_marrakesh} qubits,
a few minutes after that device's run, shows the opposite mismatch: per-CZ errors two to three times the
calibration values (second block of Table~\ref{tab:rb}), on a device that passed. Calibration tables can be
optimistic or complete and still not predict the verdict; that is the case for measuring the application
quantity directly.

\begin{table}[htbp]
\centering
\caption{Same-day randomised benchmarking on the route-3 / idle-control qubits of \dev{ibm\_kingston}
(2026-11-23, nine hours after the idle control of Table~\ref{tab:scores}) and on the \dev{ibm\_marrakesh} qubits
(minutes after that run). Fit $A\alpha^m + 2^{-n}$; error per
Clifford $(1 - 2^{-n})(1 - \alpha)$; per-gate error divides by the mean number of pulses (single-qubit: $\sqrt{X}$
and $X$, $Z$ rotations being virtual) or CZ gates per Clifford in the transpiled sequences. Calibration: IBM's
value at submission. Uncertainties are fit standard errors.}
\label{tab:rb}
\footnotesize
\begin{tabular}{lcccc}
\toprule
target & $\alpha$ & error per Clifford & per-gate error (RB) & per-gate error (calibration) \\
\midrule
qubit 67 & 0.99969(4) & $1.6(2)\times10^{-4}$ & $1.9\times10^{-4}$ & $1.7\times10^{-4}$ \\
qubit 68 & 0.99969(4) & $1.6(2)\times10^{-4}$ & $1.8\times10^{-4}$ & $1.5\times10^{-4}$ \\
qubit 57 & 0.99973(5) & $1.4(2)\times10^{-4}$ & $1.6\times10^{-4}$ & $2.2\times10^{-4}$ \\
qubit 66 & 0.99938(5) & $3.1(3)\times10^{-4}$ & $3.6\times10^{-4}$ & $4.7\times10^{-4}$ \\
qubit 59 (ancilla) & 0.99972(4) & $1.4(2)\times10^{-4}$ & $1.7\times10^{-4}$ & $2.7\times10^{-4}$ \\
coupler 57--67 & 0.99704(17) & $2.2(1)\times10^{-3}$ & $1.4\times10^{-3}$ & $1.9\times10^{-3}$ \\
coupler 66--67 & 0.99623(26) & $2.8(2)\times10^{-3}$ & $1.8\times10^{-3}$ & $2.0\times10^{-3}$ \\
coupler 67--68 & 0.99719(18) & $2.1(1)\times10^{-3}$ & $1.3\times10^{-3}$ & $1.0\times10^{-3}$ \\
\midrule
\multicolumn{5}{l}{\textit{\dev{ibm\_marrakesh}, qubits of the marrakesh6 run}}\\
qubit 87 & 0.99910(9) & $4.5(5)\times10^{-4}$ & $5.4\times10^{-4}$ & $4.4\times10^{-4}$ \\
qubit 86 & 0.99880(17) & $6.0(9)\times10^{-4}$ & $7.1\times10^{-4}$ & $4.3\times10^{-4}$ \\
qubit 88 & 0.99975(9) & $1.2(5)\times10^{-4}$ & $1.5\times10^{-4}$ & $2.7\times10^{-4}$ \\
qubit 97 & 0.99838(11) & $8.1(6)\times10^{-4}$ & $9.6\times10^{-4}$ & $6.9\times10^{-4}$ \\
coupler 86--87 & 0.9864(13) & $1.02(10)\times10^{-2}$ & $6.5\times10^{-3}$ & $2.0\times10^{-3}$ \\
coupler 87--88 & 0.99189(24) & $6.1(2)\times10^{-3}$ & $3.8\times10^{-3}$ & $1.8\times10^{-3}$ \\
coupler 87--97 & 0.9879(10) & $9.1(8)\times10^{-3}$ & $5.8\times10^{-3}$ & $1.7\times10^{-3}$ \\
\bottomrule
\end{tabular}
\end{table}

\begin{figure}[htbp]
\centering
\includegraphics[width=\textwidth]{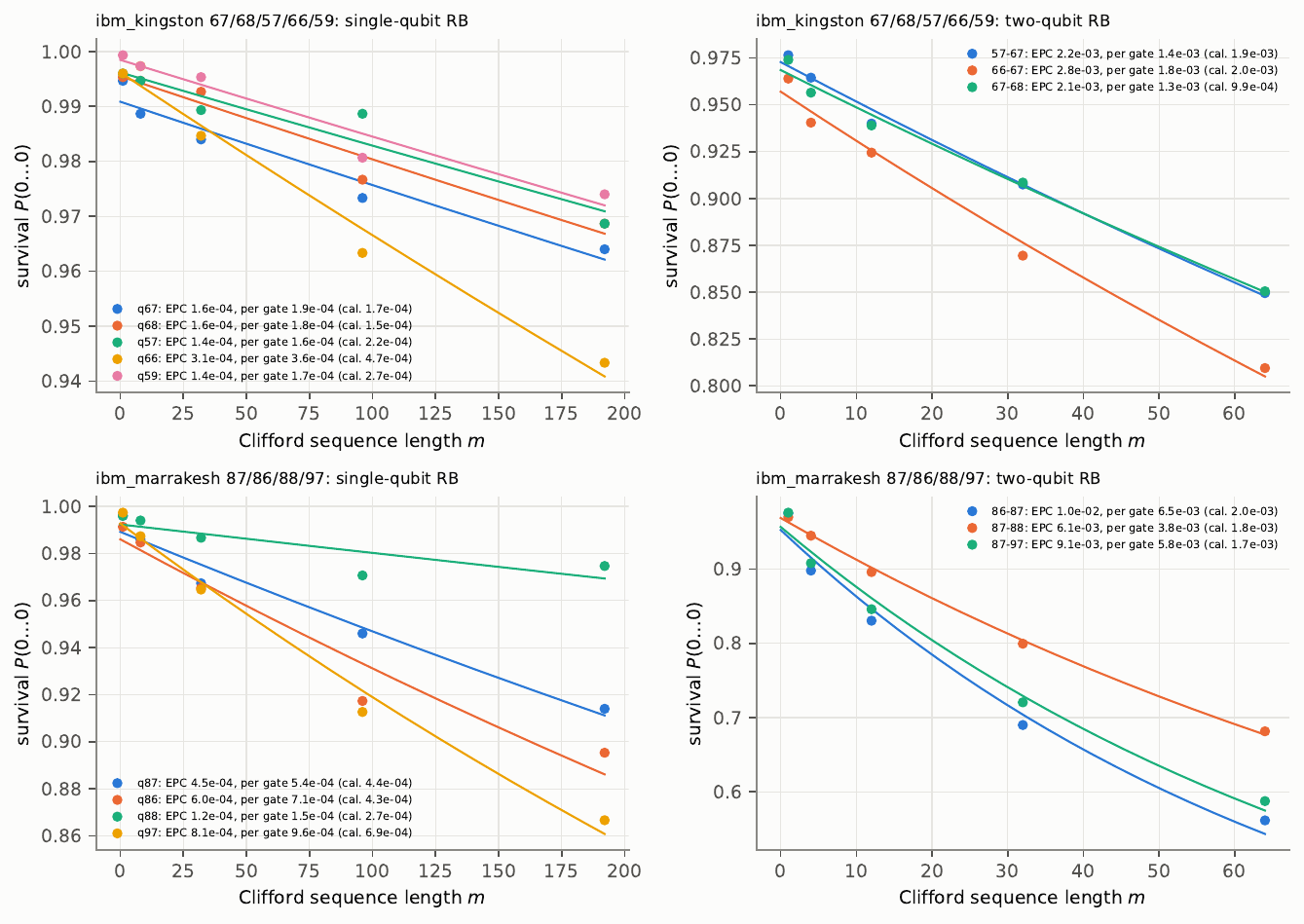}
\caption{The randomised-benchmarking data behind Table~\ref{tab:rb}: survival probability of the all-zero
outcome against Clifford sequence length (points: mean over seeds, 500 shots each) and the fits
$A\alpha^m + 2^{-n}$. Left: single-qubit RB, run simultaneously on the listed qubits. Right: two-qubit RB on
each coupler. Top: \dev{ibm\_kingston}; bottom: \dev{ibm\_marrakesh}, where the decay is three to five times
faster than the calibration predicts.}
\label{fig:rb}
\end{figure}

\begin{table}[htbp]
\centering
\caption{Calibration in force at submission for every hardware run: mean over the qubits and couplers of the
deepest circuit / device median at the same snapshot. Readout and two-qubit errors in \%, $T_1$ and $T_2$ in
\textmu s. Verdicts as in Table~\ref{tab:scores}.}
\label{tab:calibration}
\footnotesize
\setlength{\tabcolsep}{4pt}
\begin{tabular}{llccccc}
\toprule
run & snapshot (UTC+8) & readout & 2q gate (worst) & $T_1$ & $T_2$ & verdict \\
\midrule
fez minimal & 2026-10-25 11:04 & 0.72 / 1.08 & 0.32 (0.58) / 0.25 & 163 / 120 & 134 / 92 & FAIL \\
kingston minimal & 2026-10-25 12:25 & 0.64 / 0.95 & 0.12 (0.14) / 0.17 & 235 / 241 & 223 / 148 & PASS \\
kingston minimal\_raw & 2026-10-25 20:18 & 0.79 / 0.99 & 0.12 (0.14) / 0.17 & 293 / 252 & 199 / 160 & PASS \\
kingston zne\_partial & 2026-10-25 12:46 & 0.64 / 0.95 & 0.12 (0.14) / 0.17 & 235 / 241 & 223 / 148 & PASS \\
fez fez\_avoid23 & 2026-11-23 01:32 & 0.57 / 1.09 & 0.17 (0.19) / 0.25 & 160 / 140 & 153 / 103 & PASS \\
kingston route3\_raw & 2026-11-23 01:26 & 0.58 / 1.07 & 0.18 (0.22) / 0.20 & 238 / 227 & 235 / 128 & FAIL \\
kingston route1\_r3layout & 2026-11-23 02:17 & 0.70 / 1.02 & 0.18 (0.22) / 0.20 & 221 / 227 & 202 / 128 & PASS \\
kingston route1\_idle & 2026-11-23 02:17 & 0.70 / 1.02 & 0.18 (0.22) / 0.20 & 221 / 227 & 202 / 128 & FAIL \\
kingston route3\_rerun & 2026-11-23 02:17 & 0.65 / 1.02 & 0.18 (0.22) / 0.20 & 238 / 227 & 235 / 128 & PASS \\
kingston route1\_idle\_dd & 2026-11-23 02:57 & 0.70 / 1.02 & 0.18 (0.22) / 0.20 & 221 / 227 & 202 / 128 & FAIL \\
kingston route3\_dd & 2026-11-23 02:57 & 0.65 / 1.02 & 0.18 (0.22) / 0.20 & 238 / 227 & 235 / 128 & FAIL \\
kingston route3\_dd\_8 & 2026-11-23 03:20 & 0.65 / 1.02 & 0.18 (0.22) / 0.20 & 238 / 227 & 235 / 128 & PASS \\
kingston route3\_dd\_8\_r2 & 2026-11-23 03:35 & 0.68 / 1.03 & 0.18 (0.22) / 0.20 & 238 / 227 & 235 / 128 & PASS \\
kingston route3\_dd\_8\_r3 & 2026-11-23 03:35 & 0.68 / 1.03 & 0.18 (0.22) / 0.20 & 238 / 227 & 235 / 128 & PASS \\
marrakesh marrakesh6 & 2026-11-23 11:05 & 1.58 / 1.61 & 0.19 (0.20) / 0.24 & 244 / 168 & 108 / 87 & PASS \\
kingston minimal\_raw\_r2 & 2026-11-23 03:35 & 0.84 / 1.03 & 0.21 (0.40) / 0.20 & 244 / 227 & 154 / 128 & PASS \\
\bottomrule
\end{tabular}
\end{table}

\section{Range-statistic scores on the device noise models}
\label{app:range}

Table~\ref{tab:range} gives the range-statistic $V$ for every device-model, route and mitigation combination of
Sec.~\ref{sec:mitigation}. It is reported for completeness; by Sec.~\ref{sec:score} this statistic is inflated
by estimator noise, which is why the PEC rows of route 2 (where the quasi-probability sample budget was far too
small for $\gamma^N \sim 10^3$) show unphysical values with collapsed confidence intervals. ``raw (PEC depth)''
is the un-mitigated 4-step circuit set that PEC is compared against.

\begin{table}[htbp]
\centering
\caption{Range-statistic visibility $V$ by device noise model, route and mitigation. CI: 95\,\% bootstrap
(binomial resampling for raw and ZNE; disjoint PEC sample subsets). $V_\mathrm{ideal}$ is the Trotter-limited
value of the same circuit configuration. $\Vexact = 0.0691$ throughout.}
\label{tab:range}
\footnotesize
\setlength{\tabcolsep}{4pt}
\begin{tabular}{llclcccrr}
\toprule
model & route & steps & mitigation & $V$ & 95\,\% CI & $V_\mathrm{ideal}$ & 2q gates & shots \\
\midrule
Sherbrooke & 1 & 16 & raw & 0.0519 & [0.047, 0.060] & 0.0735 & $6.69\times10^{4}$ & $5.47\times10^{6}$ \\
Sherbrooke & 1 & 16 & ZNE & 0.0577 & [0.053, 0.067] & 0.0735 & $5.95\times10^{5}$ & $1.64\times10^{7}$ \\
Sherbrooke & 1 & 4 & raw (PEC depth) & 0.0318 & [0.030, 0.034] & 0.0411 & $9.88\times10^{3}$ & $3.04\times10^{7}$ \\
Sherbrooke & 1 & 4 & PEC & 0.0406 & [0.043, 0.065] & 0.0411 & $5.07\times10^{6}$ & $6.08\times10^{7}$ \\
Sherbrooke & 2 & 16 & raw & 0.0681 & [0.062, 0.079] & 0.0709 & $3.75\times10^{4}$ & $6.08\times10^{5}$ \\
Sherbrooke & 2 & 16 & ZNE & 0.0415 & [0.033, 0.054] & 0.0709 & $2.06\times10^{5}$ & $1.82\times10^{6}$ \\
Sherbrooke & 2 & 4 & raw (PEC depth) & 0.0134 & [0.011, 0.017] & 0.0420 & $1.52\times10^{4}$ & $6.08\times10^{6}$ \\
Sherbrooke & 2 & 4 & PEC & 0.2986 & [0.299, 0.299] & 0.0420 & $7.80\times10^{6}$ & $1.22\times10^{7}$ \\
Sherbrooke & 3 & 16 & raw & 0.0445 & [0.043, 0.054] & 0.0741 & $7.42\times10^{4}$ & $5.47\times10^{6}$ \\
Sherbrooke & 3 & 16 & ZNE & 0.0470 & [0.045, 0.059] & 0.0741 & $6.60\times10^{5}$ & $1.64\times10^{7}$ \\
Sherbrooke & 3 & 4 & raw (PEC depth) & 0.0290 & [0.028, 0.032] & 0.0417 & $1.50\times10^{4}$ & $3.04\times10^{7}$ \\
Sherbrooke & 3 & 4 & PEC & 0.0524 & [0.068, 0.190] & 0.0417 & $7.72\times10^{6}$ & $6.08\times10^{7}$ \\
Torino & 1 & 16 & raw & 0.0594 & [0.057, 0.069] & 0.0735 & $6.69\times10^{4}$ & $5.47\times10^{6}$ \\
Torino & 1 & 16 & ZNE & 0.0654 & [0.063, 0.078] & 0.0735 & $5.95\times10^{5}$ & $1.64\times10^{7}$ \\
Torino & 1 & 4 & raw (PEC depth) & 0.0363 & [0.035, 0.039] & 0.0411 & $9.73\times10^{3}$ & $3.04\times10^{7}$ \\
Torino & 1 & 4 & PEC & 0.0400 & [0.037, 0.053] & 0.0411 & $4.99\times10^{6}$ & $6.08\times10^{7}$ \\
Torino & 2 & 16 & raw & 0.0257 & [0.022, 0.037] & 0.0709 & $3.75\times10^{4}$ & $6.08\times10^{5}$ \\
Torino & 2 & 16 & ZNE & 0.0284 & [0.024, 0.042] & 0.0709 & $2.06\times10^{5}$ & $1.82\times10^{6}$ \\
Torino & 2 & 4 & raw (PEC depth) & 0.0198 & [0.019, 0.023] & 0.0420 & $1.75\times10^{4}$ & $6.08\times10^{6}$ \\
Torino & 2 & 4 & PEC & 0.1917 & [0.192, 0.192] & 0.0420 & $8.97\times10^{6}$ & $1.22\times10^{7}$ \\
Torino & 3 & 16 & raw & 0.0571 & [0.054, 0.068] & 0.0741 & $7.42\times10^{4}$ & $5.47\times10^{6}$ \\
Torino & 3 & 16 & ZNE & 0.0571 & [0.057, 0.071] & 0.0741 & $6.60\times10^{5}$ & $1.64\times10^{7}$ \\
Torino & 3 & 4 & raw (PEC depth) & 0.0381 & [0.036, 0.041] & 0.0417 & $1.34\times10^{4}$ & $3.04\times10^{7}$ \\
Torino & 3 & 4 & PEC & 0.0463 & [0.039, 0.060] & 0.0417 & $6.86\times10^{6}$ & $6.08\times10^{7}$ \\
\bottomrule
\end{tabular}
\end{table}

\section{Mirror symmetry under noise}
\label{app:symnoise}

\paragraph{Proposition.}
Let $U_x = \exp(-i\pi\sum_k S_{kx})$ act on all spins (electrons and nuclei). For the Hamiltonian of
Eq.~\eqref{eq:H} with diagonal hyperfine tensors, $U_x H(\theta) U_x^\dagger = H(\pi-\theta)$, and
$U_x P_S U_x^\dagger = P_S$, $U_x K U_x^\dagger = K$, $U_x \rho_0 U_x^\dagger = \rho_0$. Let the noisy
simulation be the composition $\mathcal{E}_N \circ \mathcal{U}_N \circ \cdots \circ \mathcal{E}_1 \circ
\mathcal{U}_1$ of the ideal gate layers $\mathcal{U}_j(\theta)$ and noise channels $\mathcal{E}_j$, followed by
the singlet projection. If every $\mathcal{E}_j$ is $U_x$-covariant, then the noisy yield satisfies
$\PhiS(\theta) = \PhiS(\pi-\theta)$ exactly.

\paragraph{Proof.}
$U_x$ maps each exponentiated Pauli term $e^{-ic\,\sigma(\theta)dt}$ of the step to the corresponding term of
the $\pi-\theta$ step, because the Zeeman term $\hat n(\theta)\cdot\mathbf{S}$ goes to
$\hat n(\pi-\theta)\cdot\mathbf{S}$ and the hyperfine, exchange and dipolar terms are even in the number of
$y$ and $z$ operators. Hence $U_x\,\mathcal{U}_j(\theta)(\rho)\,U_x^\dagger = \mathcal{U}_j(\pi-\theta)(U_x\rho
U_x^\dagger)$, and by covariance the same holds for each $\mathcal{E}_j$. Starting from the invariant $\rho_0$
and ending with the invariant $P_S$, the two noisy yields coincide. $\square$

\paragraph{Which channels are covariant.}
$U_x$ conjugation sends $X \to X$, $Y \to -Y$, $Z \to -Z$ on each qubit. A channel with Kraus operators
$\{\sqrt{p_\sigma}\,\sigma\}$ over Pauli strings is invariant under these sign changes, so all Pauli channels
(depolarising, dephasing, Pauli-twirled gate noise, and products of them) are covariant. A coherent single-qubit
rotation $e^{-i\phi Z/2}$ is mapped to $e^{+i\phi Z/2}$ and is not, and the same holds for $Y$; $e^{-i\phi X/2}$ is
mapped to itself and is covariant. Amplitude damping, with Kraus operators $|0\rangle\langle 0| +
\sqrt{1-\gamma}\,|1\rangle\langle 1|$ and $\sqrt{\gamma}\,|0\rangle\langle 1|$, is mapped to damping toward
$|1\rangle$ and is not covariant either. The proposition is about symmetry only: it does not say that covariant
noise preserves the sign of the modulation.

\paragraph{Numerical check.}
On the state-vector engine of Sec.~\ref{sec:circuits}, a Pauli channel with probability 0.05 per qubit per
Trotter step, sampled as trajectories with the same random stream for $\theta$ and $\pi-\theta$, preserves
$\PhiS(\theta) = \PhiS(\pi-\theta)$ to $10^{-10}$ while shrinking the contrast; a $0.3$\,rad $Z$ rotation on
one electron per step breaks it at the $10^{-3}$ level
(\texttt{tests/test\_mirror\_symmetry\_noise.py}).
Table~\ref{tab:coherent} adds one coherent rotation per step to the hardware circuits (16 steps, 4 grid
intervals). An $X$ rotation keeps the symmetry to rounding and inverts the curve; $Y$ and $Z$ rotations break the
symmetry and leave the sign of the average curve intact up to 0.6\,rad. A static $Z$ rotation on one electron is
therefore not enough to explain the inversion by idle time, in line with the failed fit of Sec.~\ref{sec:results}.

\begin{table}[htbp]
\centering
\caption{One coherent rotation of angle $\phi$ per Trotter step on one electron qubit, noise-free otherwise: paired
antisymmetric amplitude $A$ (defined below) and correlation of the averaged yield curve with the reference.}
\label{tab:coherent}
\small
\begin{tabular}{llcccccc}
\toprule
 & & \multicolumn{2}{c}{$\phi = 0.1$} & \multicolumn{2}{c}{$\phi = 0.3$} & \multicolumn{2}{c}{$\phi = 0.6$} \\
axis & qubit & $A$ & corr. & $A$ & corr. & $A$ & corr. \\
\midrule
$X$ & $\mathbf{S}_1$ & 0 & $+0.99$ & 0 & $-0.92$ & 0 & $-0.99$ \\
$X$ & $\mathbf{S}_2$ & 0 & $+1.00$ & 0 & $-0.05$ & 0 & $-1.00$ \\
$Y$ & $\mathbf{S}_1$ & 0.009 & $+1.00$ & 0.023 & $+0.95$ & 0.033 & $+0.54$ \\
$Y$ & $\mathbf{S}_2$ & 0.008 & $+1.00$ & 0.022 & $+0.99$ & 0.028 & $+0.91$ \\
$Z$ & $\mathbf{S}_1$ & 0.053 & $+0.99$ & 0.119 & $+0.97$ & 0.098 & $+0.94$ \\
$Z$ & $\mathbf{S}_2$ & 0.053 & $+1.00$ & 0.118 & $+0.99$ & 0.093 & $+0.96$ \\
\bottomrule
\end{tabular}
\end{table}

\paragraph{Hardware.}
Table~\ref{tab:asym} gives, for every run, the paired antisymmetric amplitude $A = \langle
\mathrm{rms}_\theta[(\Phi_c(\theta) - \Phi_{\bar c}(\pi-\theta))/2]\rangle_c$, which vanishes for the ideal circuits,
against a null obtained by adding binomial shot noise to the symmetrised data. Most runs, passing or failing, break
the symmetry well above shot noise. The asymmetry does not follow the verdict: the inverted \dev{ibm\_fez} run has a
smaller $A$ than several runs that pass, as expected if its main error is an $X$-type rotation, and the two
pinned-layout route-1 runs on the same qubits of \dev{ibm\_kingston} differ by a factor of seven in $A$ while their
averaged curves agree. Five of the six route-3 runs have the largest values. We report the asymmetry as a diagnostic
and leave the verdict to the sign of the shape correlation.

\begin{table}[htbp]
\centering
\caption{Mirror asymmetry of the raw hardware curves: paired antisymmetric amplitude $A$, its shot-noise null (mean
$\pm$ sd over 1000 resamples of the symmetrised data), and the excess in standard deviations. Runs marked $*$ carry
the $t = 0$ layout artefact of Table~\ref{tab:scores}.}
\label{tab:asym}
\small
\begin{tabular}{llcccc}
\toprule
run & verdict & shape corr. & $A$ & null & $z$ \\
\midrule
\dev{ibm\_kingston} route3\_dd\_8\_r2 & PASS & $+0.62$ & 0.077 & $0.018 \pm 0.003$ & 20 \\
\dev{ibm\_kingston} route3\_dd\_8\_r3 & PASS & $+0.72$ & 0.077 & $0.019 \pm 0.003$ & 18 \\
\dev{ibm\_kingston} route3\_raw & FAIL & $-0.48$ & 0.076 & $0.017 \pm 0.003$ & 21 \\
\dev{ibm\_kingston} route3\_dd\_8 & PASS & $+0.69$ & 0.063 & $0.018 \pm 0.003$ & 16 \\
\dev{ibm\_kingston} route3\_rerun & PASS & $+0.63$ & 0.058 & $0.020 \pm 0.003$ & 12 \\
\dev{ibm\_kingston} route1\_r3layout & PASS & $+0.84$ & 0.050 & $0.004 \pm 0.001$ & 66 \\
\dev{ibm\_kingston} route3\_dd & FAIL & $+0.39$ & 0.050 & $0.016 \pm 0.003$ & 14 \\
\dev{ibm\_kingston} route1\_idle\_dd & FAIL & $+0.20$ & 0.046 & $0.005 \pm 0.001$ & 56 \\
\dev{ibm\_kingston} minimal\_raw\_r2 & PASS & $+0.99$ & 0.045 & $0.004 \pm 0.001$ & 59 \\
\dev{ibm\_kingston} route1\_idle & FAIL & $-0.66$ & 0.034 & $0.004 \pm 0.001$ & 44 \\
\dev{ibm\_fez} minimal & FAIL & $-0.67$ & 0.027 & $0.004 \pm 0.001$ & 33 \\
\dev{ibm\_marrakesh} marrakesh6 & PASS & $+0.97$ & 0.013 & $0.004 \pm 0.001$ & 11 \\
\dev{ibm\_kingston} minimal$^{*}$ & PASS & $+0.81$ & 0.011 & $0.006 \pm 0.001$ & 5 \\
\dev{ibm\_fez} fez\_avoid23 & PASS & $+0.89$ & 0.010 & $0.005 \pm 0.001$ & 8 \\
\dev{ibm\_kingston} zne\_partial$^{*}$ & PASS & $+0.95$ & 0.007 & $0.006 \pm 0.001$ & 1 \\
\dev{ibm\_kingston} minimal\_raw & PASS & $+0.98$ & 0.007 & $0.004 \pm 0.001$ & 3 \\
\bottomrule
\end{tabular}
\end{table}

\end{document}